# The Geoscience and Observables of Hot Rocky Exoplanets

**Jacob Lustig-Yaeger[1] · Claire Marie Guimond[2] · Hannah Diamond-Lowe[3] · Avi M. Mandell[4] · Paul K. Byrne[5] · Diogo L. Lourenço[2] · Svetlana Berdyugina[6,7] · Tilman Spohn[8] · Renyu Hu[9,10] · Francesca Miozzi[11,12] · Elsa Ducrot[13,14] · Tim Lichtenberg[15] · Brice-Olivier Demory[16]**

**Abstract**

The launch and early success of the James Webb Space Telescope (JWST) have opened the first practical observational window into the atmospheres and surfaces of rocky exoplanets. In the near term, the most accessible targets are warm to hot rocky planets that transit small M-dwarf stars, for which transmission spectra, secondary eclipses, and phase curves can probe the presence or absence of substantial secondary atmospheres. Early JWST observations have produced strong evidence for airless or thin-atmosphere rocky worlds, while robust detections of secondary atmospheres around small M-dwarf planets remain challenging. In this review, we connect these observational constraints to the geoscience of rocky planetary surfaces. We discuss how igneous differentiation, melt fraction, host-star chemical diversity, crustal evolution, and space weathering shape plausible exoplanet surfaces, with Earth-like secondary crusts emerging as a likely common outcome but not the only possible surface state. We review how JWST can test key hypotheses for hot rocky planets, including mapping the cosmic shoreline in M-dwarf systems and assessing whether basaltic surfaces are common. Finally, we highlight the laboratory, Solar System, and observational advances needed to interpret the emerging population of hot rocky worlds.

## 1 Introduction

With the James-Webb Space Telescope (JWST) on-sky, astronomy now has the precision to perform a search for small transiting planet atmospheres in M dwarf (the smallest, coolest, and most common type of main-sequence star in the Milky Way) systems (McElwain et al. 2023; Rigby et al. 2023), and the rich science cases that they enable (e.g., Espinoza and Perrin 2025; Kreidberg and Stevenson 2025). Growing astrobiology work has helped to establish that habitability and life-as-we-know-it on Earth appear to be remotely detectable in large part due to the liquid water and life on the surface, and their manifest chemical and climatic influence on the global atmospheric composition (e.g., Sagan et al. 1993; Des Marais et al. 2002; Seager et al. 2005; Schwieterman and Leung 2024). However, before any meaningful statements on the presence of life on M dwarf rocky planets can be realized, observations must first lend insight to the basic nature of the Earth-sized worlds in

Extended author information available on the last page of the article

M dwarf systems, including but not limited to, whether or not small planets can produce and maintain secondary atmospheres in M dwarf systems. Therefore, while opportunities to understand small planets in M dwarf systems have never been better, practical and theoretical challenges have emerged that steer the science towards the population of warm/hot rocky exoplanets ($\mathrm{T_{eq}} \gtrapprox 400$ K) (Kreidberg and Stevenson 2025). This review article is focused on near term JWST capabilities to constrain the first order nature of hot rocky exoplanets and their fundamental surface characteristics, as a critical first step on a much longer scientific journey.

For small rocky planets—worlds whose measured radii and masses are consistent with terrestrial bulk densities—the so called “M-dwarf opportunity” funnels us at present to the study of transiting systems around small, low mass M dwarf stars. M dwarfs hold a number of advantages for detecting and characterizing rocky planets: their small sizes and low masses boost transit and radial velocity detection signals; their low equilibrium temperatures mean that habitable zones lie on days- to weeks-long orbits; and they are plentiful in the Solar neighborhood. The probability that a planet transits increases for short-orbital periods, and indeed most of the nearby detected rocky planets have short period orbits where they transit frequently. These factors result in a geometric observational bias favoring the study of small exoplanets orbiting small stars. Furthermore these low effective temperature stars are also faint enough for JWST’s extremely sensitive near infrared (NIR) and mid infrared (MIR) capabilities, and thus the majority of early JWST observations of rocky exoplanets focus on highly-irradiated worlds in M-dwarf systems (e.g., Moran et al. 2023; Lustig-Yaeger et al. 2023; Greene et al. 2023; Zieba et al. 2023b; May et al. 2023; Lim et al. 2023; Zhang et al. 2024; Xue et al. 2024; Weiner Mansfield et al. 2024b; Wachiraphan et al. 2024; Scarsdale et al. 2024; August et al. 2025).

While M-dwarf rocky planets are amenable to observations with current instrumentation, this narrow slice of the stellar population also presents significant challenges both in practice, due to stellar contamination in transit that obfuscates small signals from small planets (Rackham et al. 2019; Lim et al. 2023), and due to substantial rates of atmospheric loss that are predicted to readily strip low-mass planets of their atmospheres (Dong et al. 2018; Kubyshkina et al. 2026). This putative “M-dwarf peril” raises key first order questions on whether rocky planets in M-dwarf systems can maintain substantial atmospheres over long timescales and how distant exoplanets must be from their host star before they can. Answering these questions can inform us about the empirical diversity of M-dwarf rocky planet atmospheres and surfaces, and which physical processes have sculpted this population. As we discuss in greater detail in Sect. 2, early JWST results on hot rocky exoplanets have produced evidence of airless worlds, but obtaining robust evidence of atmospheres on rocky exoplanets around an M dwarf remains more challenging.

In this review article, we focus on near term JWST capabilities to constrain the first order nature of hot rocky exoplanets. We limit the scope of our review primarily to planets warm enough to be observable in secondary eclipse ($\gtrsim$400 K), but generally below the irradiation regime in which persistent surface magma oceans are expected ($T_{\mathrm{eq}} \lesssim 1500 - 2000$ K)—corresponding roughly to the range from Mercury’s equilibrium temperature to the solidus temperature of rock. We hope this review article may bridge an interdisciplinary gap and be useful as a primer and reference on planetary geology/geoscience for exoplanet astronomers and on exoplanet astronomy for planetary geologists/geoscientists. In Sect. 2, we review the state of the field in terms of observational capabilities in the JWST era and results to date. In Sect. 3, we review potential solid surface compositions of hot rocky exoplanets. In Sect. 4, we review potential observables and population-level tests for hot rocky exoplanets. We conclude in Sect. 5.

# 2 State of the Field: How Well Are Observations Able to Constrain the Nature of Hot Rocky Exoplanets?

## 2.1 Pre-JWST: Ground-Based and the Spitzer and Hubble Space Telescopes

Observations that can constrain the surface and atmospheric properties of rocky planets have matured rapidly since the early transit and radial velocity detections of potentially volatile-poor transiting planets with the Kepler Space Telescope (e.g., Batalha et al. 2011, 2013) and ground-based observatories (e.g., McArthur et al. 2004; Rivera et al. 2005; Gillon et al. 2016).

The first attempts to measure the atmospheric properties of small planets utilized transmission spectroscopy to search for signs of water vapor absorption in sub-Neptunes, such as for GJ 1214 b (Kreidberg et al. 2014) and HD 97658 b (Knutson et al. 2014), and secondary eclipse and full-phase photometric monitoring to measure brightness temperatures of extremely hot and close-in planets such as 55 Cnc e (Demory et al. 2016b). Due to both the small radius and the small scale height of high-mean-molecular-weight atmospheres that would be expected for small rocky planets, the signal of spectral features from atmospheric and surface absorption or emission is very small—on the order of 100 s of parts per million (ppm) or less (Morley et al. 2017; Diamond-Lowe et al. 2018, 2020a).

Due to the required level of planet-to-star measurement precision ($\sim$20–50 ppm), observations of rocky planets with the first generation of space telescopes (e.g. Hubble Space Telescope, Spitzer) and large ground-based observatories were primarily limited to initial reconnaissance of only the most favorable targets around the nearest and smallest stars and/or extremely large and hot molten worlds (Demory et al. 2016a; Diamond-Lowe et al. 2018, 2020a,b, 2023; Kreidberg et al. 2019; Zieba et al. 2022; Crossfield et al. 2022). Now, the sensitivity and stability of the James Webb Space Telescope (JWST) is opening the door to the characterization of many more potentially rocky planets.

## 2.2 In the Era of JWST

JWST began science observations in mid-2022 (Rigby et al. 2023), and has already proceeded to revolutionize the study of exoplanet atmospheres and surfaces in only the first few years of operations (please refer to Espinoza and Perrin 2025; Kreidberg and Stevenson 2025, for in-depth reviews). At this time, the pace of discovery driven by JWST is so rapid that it is almost impossible to summarize the state of knowledge without being immediately out of date. Here we attempt to illustrate the landscape of recent discoveries related to hot rocky planets.

Hot rocky planets have been examined using all three of the primary observing strategies employed to measure the atmospheres and surfaces of transiting planets: transmission spectroscopy, secondary eclipse photometry and spectroscopy, and photometric and spectroscopic orbital phase curves. These observing methods will be discussed in greater detail in Sect. 4. Intensive community-wide transit campaigns have been observing transmission spectra, which can provide a sensitive probe of molecular absorption of stellar radiation in the upper layers of a planetary atmosphere (Rustamkulov et al. 2023), but also often yield flat spectra due to aerosol absorption (e.g., Kreidberg et al. 2014) or bare rocky surfaces (e.g., Lustig-Yaeger et al. 2023). Multiple Large Programs and many Medium and Small Programs in the first several yearly Cycles of JWST observing have focused exclusively on these searches (e.g., Lustig-Yaeger et al. 2023; Alderson et al. 2024; Glidden et al. 2025;

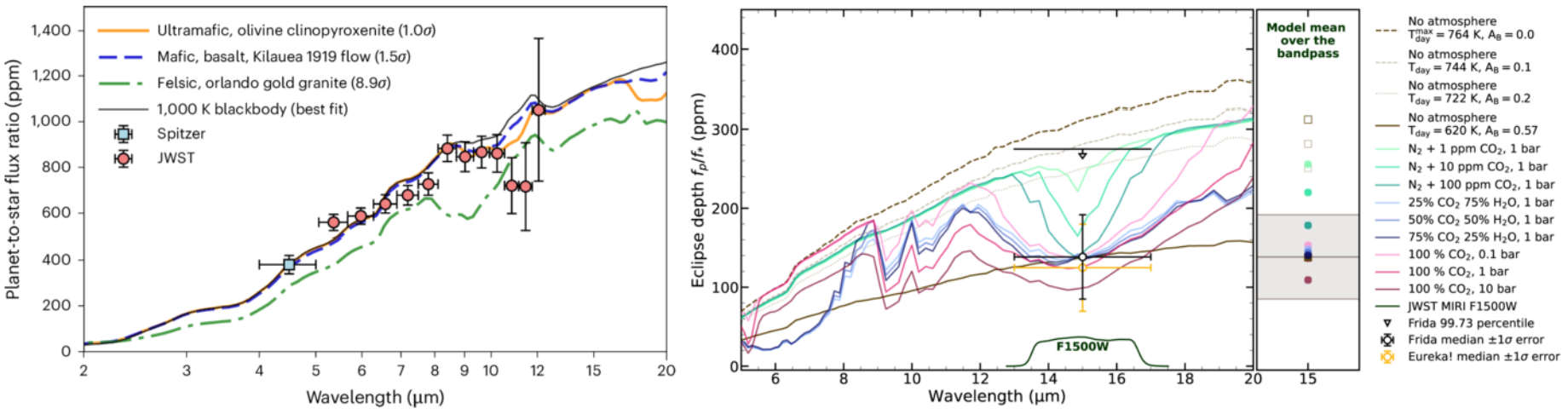

**Fig. 1** MIRI eclipse spectroscopy and photometry have proven to be powerful probes of the surfaces and atmospheres of warm to hot rocky worlds. *Left:* The MIRI LRS emission spectrum of LHS 3844b suggests that the planet does not possess an atmosphere owing to the relatively featureless nature of the spectrum and the amplitude of the rise towards longer wavelengths, which is characteristic of an airless planet with a hot dayside. Figure from Zieba et al. (2026), reproduced with permission from Springer Nature. *Right:* The 15 μm MIRI emission photometry data point of LHS 1478b is low and suggests that this planet may possess a $CO_2$-bearing atmosphere. Figure from August et al. (2025), reproduced with permission. We note that while both sub-panels have the same units, since these are different planets, the observed data points cannot be compared directly

Allen et al. 2026); to date there have been no definitive detections of atmospheric absorption in transmission spectra of small rocky planets, but we are only beginning to probe the full available parameter space and searches are ongoing that are pushing the measurement sensitivity down to more compact atmospheres (Kreidberg and Stevenson 2025). Several intriguing tentative claims of spectral signatures from molecular absorption have been made (Swain et al. 2021; Moran et al. 2023; Gressier et al. 2024; May et al. 2023; Banerjee et al. 2024), but were either not confirmed by follow up observations (Bennett et al. 2025) or high-confidence detections were cautioned due to potential stellar contamination from the transit light source (TLS) effect (Moran et al. 2023; Banerjee et al. 2024). Despite some promising results, follow-up observations at higher precision and/or additional spectral band coverage are necessary for definitive confirmation.

Observations of rocky exoplanets in secondary eclipse, when the planet passes behind the parent star, measure thermal emission from the illuminated day side of a planet. For a tidally-locked and synchronously rotating planet, which is expected for short-period, highly irradiated planets, the illuminated side is the permanent dayside. In recent years, secondary eclipses have been remarkably successful at yielding strong observational evidence of planets with no substantial atmospheres (Coy et al. 2025; Kreidberg and Stevenson 2025), as well as hinting at the presence of atmospheres in a few cases (e.g., August et al. 2025; Monaghan et al. 2025; Teske et al. 2025; Coy et al. 2026). Figure 1 highlights LHS 3844b (Zieba et al. 2026) and LHS 1478b (August et al. 2025) as two examples of tentative airless and atmospheric interpretations, respectively.

The advantage of secondary eclipse measurements are their sensitivity to both the vertical absorption profile of an atmosphere and the emission and reflectivity properties of the day-side surface or atmosphere of the planet. Rocky planets with no atmosphere have no efficient means to advect heat from their hot dayside to their cooler nightside, and so they remain hot on the observable dayside (e.g., Koll et al. 2019). Furthermore, they are expected to have dark, low albedo surfaces, which efficiently absorb incident stellar radiation and further enhance dayside heating and the observable secondary eclipse depth (Mansfield et al. 2019). However, the intrinsic degeneracy between the impact of dayside albedo and atmospheric heat redistribution can result in large uncertainties when neither property can be well-constrained; in particular, unknown surface mineralogy should be factored into constraints on heat redistribution from eclipse photometry (Hammond et al. 2025, see Sect. 4.1.1

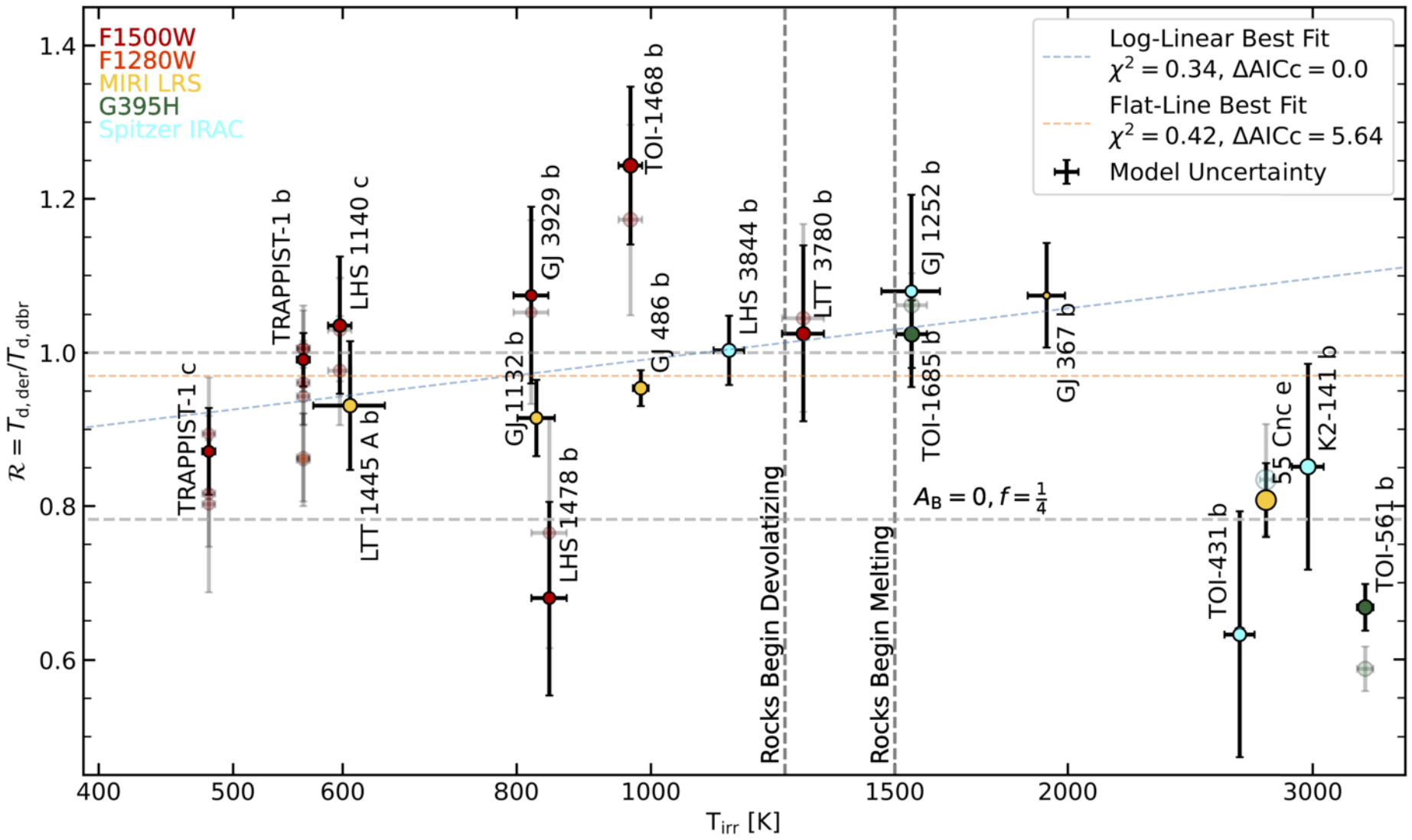

**Fig. 2** Tentative trends in rocky exoplanet dayside brightness temperature. Brightness temperatures are presented in terms of the ratio ($\mathcal{R}$) of the dayside brightness temperature derived from observations ($T_{d,der}$) relative to the theoretical maximum disk-integrated dayside temperature for a zero-albedo, zero-heat redistribution dark bare rock ($T_{d,dbr}$), as a function of planet irradiation temperature ($T_{irr}$). Although statistically tenuous with current data, both the hottest (rightmost) and coolest planets (leftmost) exhibit dayside temperatures that are below the theoretical maximum, potentially suggesting the onset of rock vapor atmospheres and more-traditional secondary atmospheres (e.g., $CO_2$-bearing), respectively. Figure reproduced with permission from Monaghan et al. (2026), copyright by the author(s)

for further discussion). Figure 2 shows a catalog of rocky exoplanet results in terms of their inferred dayside temperature relative to the theoretically predicted maximum dayside temperature. The majority of hot rocky exoplanet results skirt the upper limit of these predictions, indicating that they are likely airless bodies (Zhang et al. 2024; Weiner Mansfield et al. 2024b; Monaghan et al. 2026). Tentative and intriguing exceptions to these maximally hot rocky planets are seen at the highest temperatures in Fig. 2, where magma-oceans could produce outgassed rocky vapor atmospheres (Zhang et al. 2024; Lin and Daylan 2026). On the cooler end, tentative decreases in brightness temperatures may suggest tenuous $CO_2$ atmospheres (Coy et al. 2025; Lin and Daylan 2026), although both a larger sample and additional observational constraints are needed to confirm these hypotheses (Monaghan et al. 2026).

Where eclipse measurements record fluxes at one point in a planet’s orbit, an orbital phase curve measures the variation in hemispherically-averaged emitted and/or reflected flux as the planet completes a full orbit of the star. For synchronously rotating planets, this can produce the phase-dependent flux map of the whole planet (e.g., Knutson et al. 2007). Several JWST phase curve campaigns have been conducted for rocky exoplanets, which provide relatively firm conclusions on their airless nature (Zhang et al. 2024; Luque et al. 2025; Gillon et al. 2026). Phase curves are time-intensive and therefore tend to be less favorable for an initial reconnaissance that could be performed by a small number of eclipses. However, phase curves measure or constrain both the day-side and night-side emission, and are therefore able to measure heat redistribution directly without the impact of surface albedo degeneracies, making them potentially the most reliable first-order probe of atmospheres on hot rocky worlds (Hammond et al. 2025).

Thus far with JWST, the most optimal rocky planet targets have yielded results that primarily suggest the planets are either airless worlds or only have thin atmospheres (Zhang et al. 2024; Kreidberg and Stevenson 2025), except for a handful of small planets which are irradiated enough to sustain a lava dayside that may be able to degas volatiles efficiently, and/or have bulk densities lower than expected for a purely silicate/iron world (Hu et al. 2024; Teske et al. 2025; Coy et al. 2026; Cheverall et al. 2026). Due to the strong dependence of flux on both planetary radius and temperature, secondary eclipse and phase curve measurements are most effective for hotter and larger planets. Therefore, there is an observational bias to results in this region of planetary parameter space. This motivates deeper more time intensive surveys of cooler rocky worlds to push against this bias and test for the presence of atmospheres for planets that may more readily maintain them. Meanwhile, the growing evidence of airless rocky worlds with detectable thermal emission from planetary surfaces strongly motivates detailed follow up campaigns that can probe the surface compositions of these planets and enrich our understanding of planetary surface geology in the extrasolar domain. In the following section we elaborate on potential surface types for hot rocky exoplanets so as to be a resource to further these comparative planetology goals.

## 3 Potential Surface Types for Hot Rocky Exoplanets

To link measured emissivities and reflectance spectra to the surface composition of a planet, we need to understand what possible surfaces could exist on that planet, analogously to how we rely on a plausible set of atmospheric compositions to interpret a planet’s atmosphere from its spectrum. The initial search for signatures of rocky surfaces on exoplanets has been almost entirely based on a handful of example surface compositions, originally in Hu et al. (2012) and chosen to represent the major surface compositions in the Solar System. With large-scale JWST surveys of hot rocky exoplanets already underway, building a spectral library over the plausible parameter space is the high-priority key to any meaningful interpretation of the data. A complete database of exoplanet surface spectra requires not only *(i)* acquiring consistently-measured bidirectional reflectance spectra of representative surface materials across a range of particle sizes (dust-to-outcrop-scale) and temperatures (e.g., Fortin et al. 2022, 2024; Paragas et al. 2025; First et al. 2025; Tenthoff et al. 2024; Hammond et al. 2025); but also *(ii)* knowing what materials to include in the first place. This section reviews recent progress towards point *(ii)*. Section 3.1 presents a basic introduction to the necessary geological concepts.

### 3.1 Geological Factors Controlling Surface Composition

Geological processes cause the composition of a planet’s surface to differ from its bulk rock composition. The *crust* is the thin outer layer of the planet, differentiated from the mantle. Earth’s crust has the relative thickness of an apple skin. Crusts we observe in the present day have resulted from complex geological histories, which make it difficult to predict detailed crustal compositions from planetary bulk properties. Nevertheless, by combining observations of Earth and other bodies in the Solar System with thermodynamic models and laboratory data, we can start to answer the following questions:

1. what are the major types of surfaces observed on rocky bodies in our Solar System;

2. how does variability in bulk silicate composition translate to variability in crust composition;
3. and how are surfaces of bare rocks modified in the harsh environment of space?

Current limitations to answering these questions include the availability of thermodynamic data (which is largely constrained to Earth-like compositions), and the fact that we have no “ground truths” for what planetary surfaces look like beyond the Solar System. Furthermore, the surface of a planet is also shaped by internal dynamic processes as well as by the overall thermal and chemical evolution of its mantle. Nevertheless, we can still make broad statements about the likely compositions and evolution of rocky exoplanetary surfaces.

### 3.1.1 Igneous Crust Formation

Igneous rocks, which form when hot magma cools and solidifies, dominate the surfaces of most rocky bodies in the Solar System. The igneous crusts of the Solar System are generally divided into three categories based on their degree of differentiation from the parent mantle material, or, how much they have been “processed” geologically. *Primary* or *primordial crusts* are the direct result of the crystallisation of a magma ocean. *Secondary crusts* form from partially melting intermediate fractions (up to $\sim$30%) of a parcel of source mantle rock, and then crystallising again at or close to the surface. Earth’s oceanic basalt crust is a secondary crust constantly generated at mid-ocean ridges. *Tertiary crusts* form from the re-melting of older secondary crust. The re-melting process usually requires *(i)* an agent that lowers the melting temperature of the older rock, in all known cases water, and *(ii)* a mechanism that transports surface rocks to greater depths, where the elevated temperatures additionally promote re-melting. On modern Earth, this transport mechanism is subduction, a key feature of plate tectonics. However, alternative tectonic modes, such as the plutonic-squishy-lid mode, may also facilitate the burial of crustal rocks at sufficient depths for re-melting (Lourenço et al. 2020; Lourenço et al. 2026, this collection). Earth’s continental crust is an example of a tertiary crust.

A major variable distinguishing between these categories is the fraction of the source rock that must melt to produce them, known as the *melt fraction*. The melt fraction itself is largely controlled by how hot the mantle is with respect to its solidus temperature, the lower temperature at which mantle minerals start experiencing melt. Over time, the average mantle melt fraction decreases as the planet cools and becomes depleted of the chemical components that melt more easily, such as alkalis (Xie and Tackley 2004; Ogawa and Yanagisawa 2011; Lourenço et al. 2016). In turn, the cooling rate depends on the rate of magmatism and varies with the ratio of intrusive to extrusive magmatism (Lourenço et al. 2018).

It is the melt fraction that controls how different a crust is from its parent mantle in terms of composition. To describe the composition of crust or mantle rocks, we can list the proportions of their major oxides (such as MgO, $SiO_2$, FeO, CaO, $Al_2O_3$) or alternatively, their mineral components (such as pyroxene, olivine, and feldspar). The reason why partially-molten rock differentiates chemically from solid rock is because different constituent minerals of rocks melt at different temperatures. Bowen (1928) first introduced what is known as the liquid line of descent: as the temperature of a parcel of mantle rock increases, the first melt to form will have the composition of the constituent mineral with the lowest melting temperature. As the temperature increases further more constituent minerals are able to melt and (in a closed system) the composition of the melt approaches the composition of the original solid. Here, a melt fraction of 100% will have a composition equal to that of its parent rock. A consequence of this phenomenon is that the presence of certain high-melting-temperature minerals in crustal rocks would indicate that the source mantle had a high temperature. On Earth, the earliest known volcanic rocks formed during the Archean

— komatiites — contain more minerals rich in magnesium, such as olivine, compared to the basaltic crust formed today, which is thought to signify a hotter Archean mantle (Jaupart et al. 2007; Herzberg et al. 2010). The thermodynamics anchoring Bowen’s reaction series allow us to model the composition of partial melts given a starting composition and melt fraction, as Sect. 3.2 will discuss in the context of exoplanets.

The reverse process occurs during magma solidification. The first crystals that form are magnesium-rich (mafic) minerals, in tandem depleting the magma in magnesium. Mg-poor (felsic) minerals, such as quartz ($SiO_2$) and feldspars ($(K, Na)AlSi_3O_8$), are in general the last to crystallize due to their low melting temperature. In detail, the exact path in compositional space that a magma takes as it cools depends on how oxidizing it is: in the oxidizing magmas producing Earth’s ocean island basalts, oxygen excess favours the early precipitation of $Fe_3O_4$ directly along with Mg-rich minerals, leaving the residual magma richer in alkalis (K, Na).

This progression from mafic to felsic compositions during crystallisation underpins the formation of tertiary crust from secondary crust. One way to produce significant volumes of felsic rock is to re-melt a fraction of basaltic rock, extracting the Mg-poor components: this is how Earth’s modern continental granite crust is produced in subduction zones. Another way is to cool a magma of mafic composition and progressively remove its mafic crystals by fractional crystallisation until the residual magma is mostly $SiO_2$. The Tonalite, Trondhjemite, and Granodiorite (TTG) rocks characterizing Archean cratons are believed to have formed in this way. Because of this extra processing, felsic rocks/magmas are called “evolved”. As mentioned above, re-melting basalt usually requires the presence of water (or other volatiles), which lowers the melting temperature of the rock, along with some mechanism to transport basalt to lower depths. Nevertheless, a thick crust alone (like that of Mars) could, in principle, produce felsic magma through re-melting at its base, depending on the thermal gradient through this crust (e.g., Lee et al. 2025; Collinet et al. 2025). Furthermore, fractional crystallization of a magma with the composition of Venus crust has been shown to produce rhyolite, the extrusive equivalent of granite, even without water (Shellnutt 2013). Whether *large* volumes of such rock, such as those that comprise Earth’s continents or, perhaps, the highlands on Venus (e.g., Hashimoto et al. 2008) will often form without liquid water and subduction seems doubtful, however, given the paucity of such lithologies on the other Solar System worlds.

### 3.1.2 Primary Crusts in the Solar System and Potentially Elsewhere

The previous discussion has focused on the formation of secondary and tertiary crusts. In the Solar System, the primary crusts that crystallise directly from magma oceans generally only remain on small bodies such as asteroids; on planets, they are commonly lost to geological evolution. However, there are certain interesting places where primary crust has survived, and we discuss these here.

The preserved primary crust on parts of the Moon exemplifies another fundamental way of forming felsic crust. This crust, composed of virtually pure plagioclase, formed through a particular dynamic phenomenon. Plagioclase crystals have a low density compared to the lunar magma ocean, and so floated to the top upon crystallisation. (Smith et al. 1970; Wood et al. 1970; Warren 1990). The result of this density-driven crustal differentiation is referred to as a flotation crust. Flotation crusts are not always felsic: the small amounts of graphite in Mercury’s crust, another low-density material, may also be a remnant flotation crust (Vander Kaaden and McCubbin 2015).

Whether long-lasting flotation crusts are possible on larger (i.e. at least Earth-mass) planets remains an open question. Albarède and Blichert-Toft (2007) review the conditions nec-essary for a thick plagioclase crust to form atop a crystallizing magma ocean. First, gravity must be low enough so that pressures near the surface are low, since plagioclase is only stable and buoyant at low pressures ($\lesssim$0.5 GPa, corresponding to $\sim$30 km on Earth but $\sim$200 km on the Moon). Second, the magma ocean must be very dry, since the presence of water in the magma will render plagioclase more soluble, hence less ready to precipitate. Meanwhile, it has also been noted (Warren 1989; Harrison 2009) that plagioclase does float on very hydrous magma with greater water content than modern Earth basaltic magmas. Thin plagioclase flotation crusts may not be impossible on Earth-sized planets (Santosh et al. 2017).

## 3.2 Predicted Diversity of Exoplanet Secondary Crusts

Our aim is to understand what types of surfaces we could expect on hot rocky exoplanets, especially in the context of interpreting near-term astrophysical observations. It is possible to approach this question for the reason that the natural laws of geology, just like the natural laws of physics, apply everywhere in the Universe. Hence thermodynamic models of how secondary crust forms on Earth are used to study analogous processes on exoplanets (Fortin et al. 2022; Guimond et al. 2024). Still, thermodynamic databases calibrated to certain chemical compositions do not necessarily extrapolate to all possible compositions, and so the results discussed here are subject to database coverage and accuracy that will largely rely on future laboratory experiments to improve them. Further, we limit the discussion in this section to secondary crusts. Tertiary crusts result from the more complex processing discussed above, less tractable for an unknown planet, whilst it is uncertain whether substantial remnants of primary crusts will be preserved on planet-sized bodies.

Rocky exoplanets orbit chemically-diverse stars, so we expect that bulk mantle compositions will, to a degree, reflect the observed diversity of rock-forming element abundances in host stars (Sotin et al. 2007; Dorn et al. 2017; Unterborn and Panero 2017; Hinkel and Unterborn 2018; Putirka and Rarick 2019; Spaargaren et al. 2023; Guimond et al. 2024). As a consequence, when these mantles are partially melted, the melting sequence of constituent minerals will start at different points than Earth in compositional space. The end result will produce an analogue to Earth’s mid-ocean ridge basalt bespoke to the mantle from which it is sourced. The methods and associated caveats of “converting” stellar elemental abundances into rock compositions are reviewed in Guimond et al. (2024). In summary: first, mantle bulk composition must be determined from stellar element abundances with some assumptions about the degree of devolatilisation and the efficiency of metal core formation; second, for an assumed melt fraction, melt oxide composition is calculated from the mantle composition using an equilibrium thermodynamics model; third, the solidified crust mineralogy is also calculated from the oxide composition assuming thermochemical equilibrium. Changes in the devolatilization trends can significantly affect the planet by changing the volatiles elements (e.g., C, O, S) in the bulk planet. At the current state the sole example of an extremely diverse crust due to high carbon content in the mantle, comes from Mercury, considered to have a primary crust made of graphite (Peplowski et al. 2016). However, how changes in other light elements would affect crust generation is mostly unknown. We use “melt composition” and “crust composition” interchangeably, assuming that the melt will crystallise into a crust with the same oxide composition.

Brugman et al. (2021) performed the first melting experiments on potential exoplanet crust compositions with the purpose of producing empirical data for the mineralogical phase assemblages. The authors considered one starting composition with a higher Mg/Si ratio than Earth’s undepleted mantle, to represent Mg-enriched stars, and another with lower

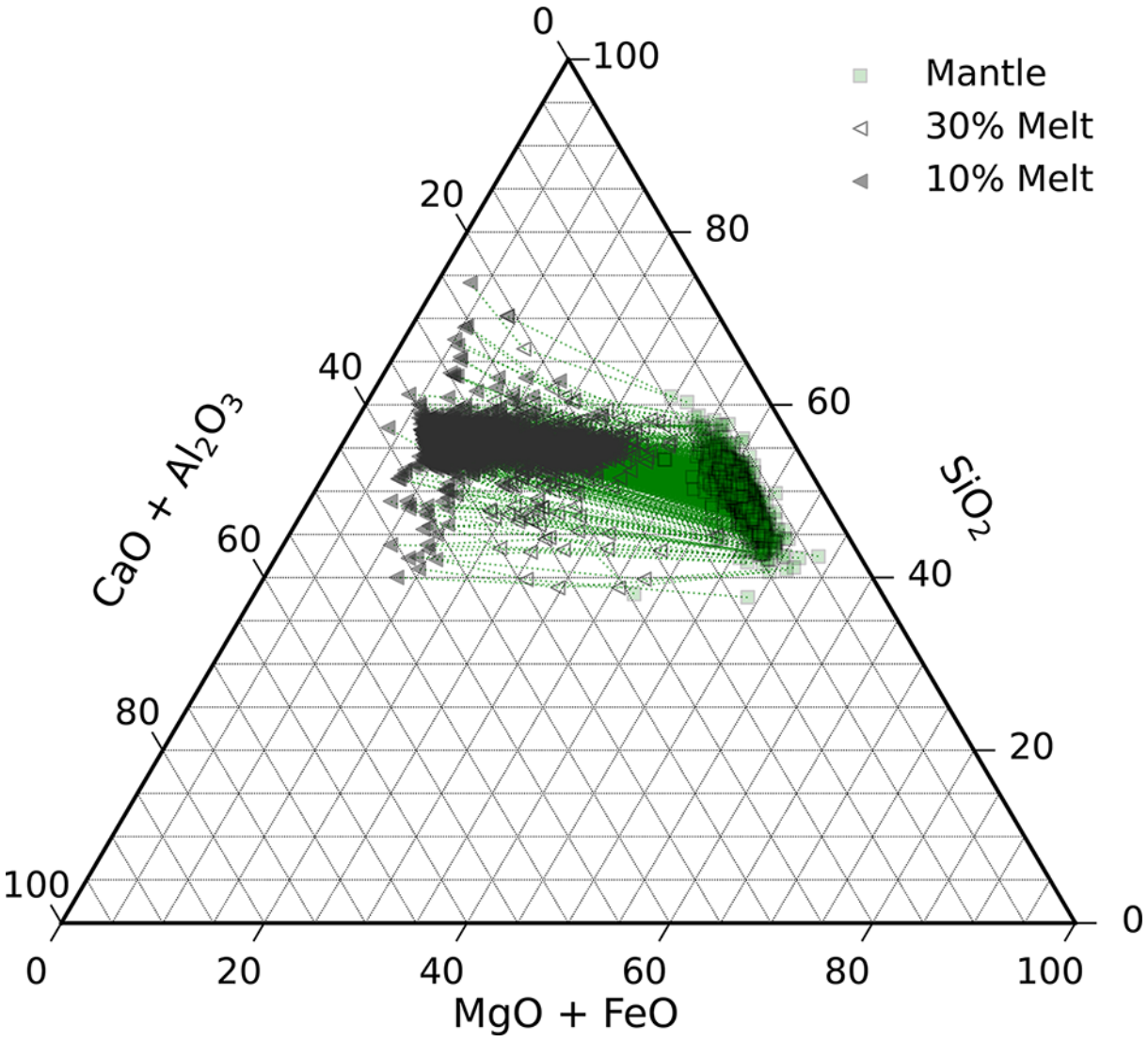

**Fig. 3** Variability of crust compositions corresponding to the partial melting of a given mantle composition (green squares) to fixed melt fractions of 30% (hollow black triangles) and 10% (filled black triangles). Green lines link like starting compositions from the mantle to different partial melt compositions. Melting calculations are from Guimond et al. (2024), performed using pMELTS at 1 GPa. Each green square corresponds to a mantle bulk oxide composition determined from the elemental abundances of a planet-hosting star in the Hypatia Catalog (Hinkel et al. 2014), assuming an Earth-like molar ratio of Fe in the mantle with respect to Fe in the bulk planet. Points closer to the top vertex are more felsic in composition, whilst points closer to the right vertex are more mafic

Mg/Si and higher Ca/Al, to probe the compositional space where Al-bearing minerals can become more prominent. Fortin et al. (2022) used a partial melting model to estimate exoplanet crust mineralogy, which would form the basis of synthetic compositions for lab measurements of emission spectra. They selected several representative mantle compositions out of those that Putirka and Rarick (2019) had previously derived from the Hypatia Catalogue of stellar elemental abundances (Hinkel et al. 2014). Fortin et al. (2022) then calculated the corresponding 30% melt compositions of these samples using the rhyolite-MELTS thermodynamic model (Gualda et al. 2012) assuming melting occurs at 1 bar. Meanwhile, Guimond et al. (2024), interested in the variability of crust compositions over the entire Hypatia Catalogue, used the pMELTS thermodynamic model (Ghiorso et al. 2002) to calculate the corresponding compositions of 10%, 20%, and 30% melt at realistic temperatures of melting between 1–4 GPa. Differences between these two studies in predicted melt compositions for a given set of input elemental abundances would be due to the different calibrations between rhyolite-MELTS and pMELTS, and to the choice of pressure at which melting occurs. The two MELTS models are adapted to different conditions, with rhyolite-MELTS suitable for very silica-rich systems, and pMELTS suitable for compositions close to Earth’s bulk mantle. As of yet, there is no one-size-fits-all thermodynamic database calibrated to the wide compositional diversity expected for exoplanet mantles and melts, pointing to the importance of laboratory studies for improving our databases.

Figure 3 shows the results of the numerical melting experiments in Guimond et al. (2024) starting from 1252 different exoplanet mantle compositions informed by the Hypatia Catalogue of planet-hosting stars (Hinkel et al. 2014). The effect of partially melting mantle

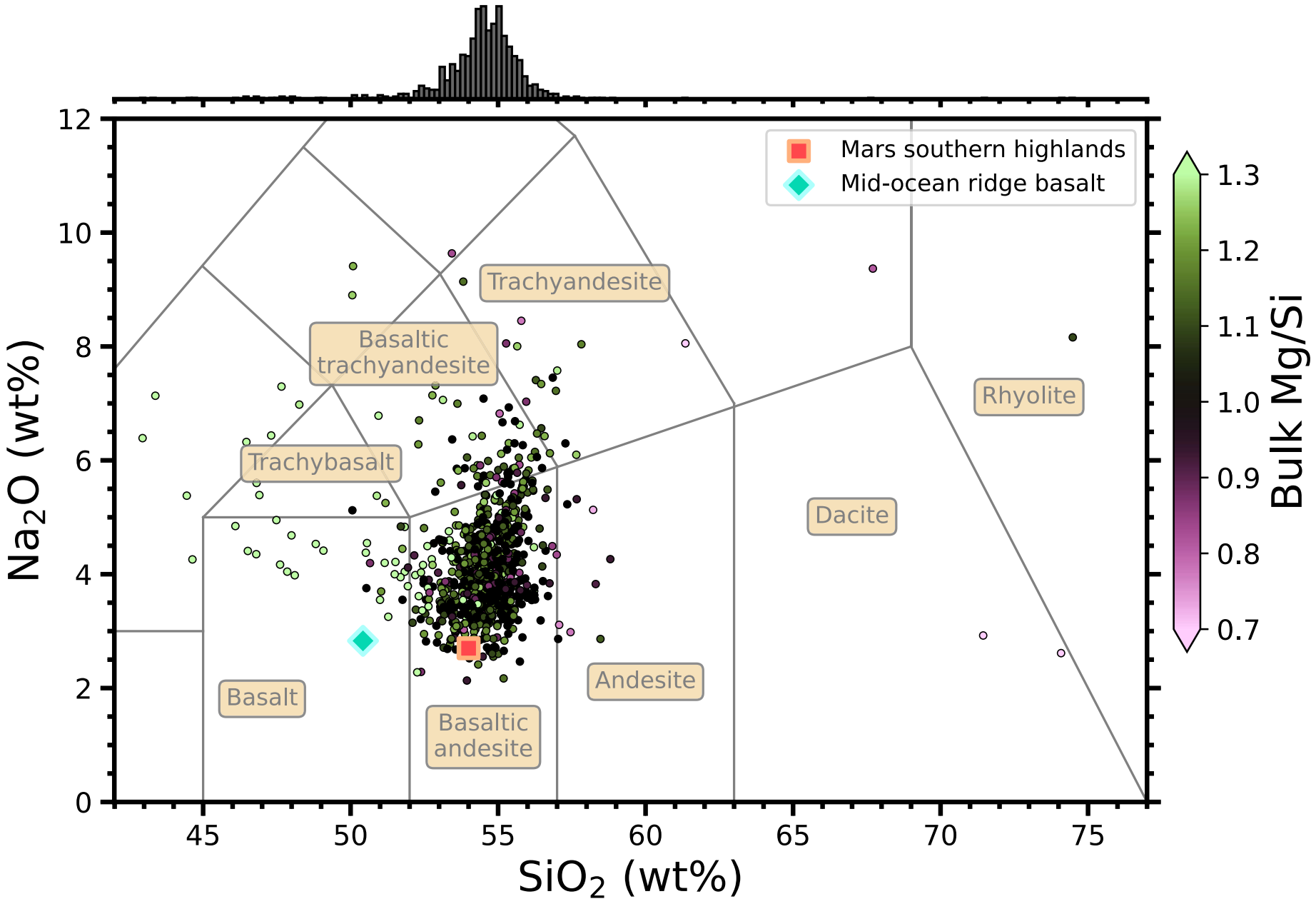

**Fig. 4** Petrology of exoplanet crust compositions after partially melting mantle compositions to a fixed melt fraction of 30%, according to the total alkali-silica system used to classify extrusive igneous rocks (where total alkali content is approximated by $Na_2O$ content for simplicity). Each circular marker represents the mantle bulk oxide composition corresponding to a planet-hosting star in the Hypatia Catalog (Hinkel et al. 2014). Colours show the mantle Mg/Si ratio. For comparison, the red square marks a representative composition of the Martian southern highlands (McSween et al. 2003), and the blue diamond marks the mean composition of Earth’s normal mid-ocean ridge basalt (N-MORB; Gale et al. 2013). Melting calculations are from Guimond et al. (2024), performed using pMELTS at 1 GPa. A histogram of $SiO_2$ content is projected along the top axis — compositions become more felsic moving rightwards along this axis. Decreasing the melt fraction would shift the compositions to higher total alkali content and slightly higher $SiO_2$ content

rocks to a fixed degree is to narrow their compositional space relative to the starting (mantle) compositions, specifically in terms of $SiO_2$ and MgO contents. Whilst partial melting systematically produces melts with more $SiO_2$ and less MgO than the parent rock, the ultimate $SiO_2$ and MgO contents of exoplanet crusts also become less diverse than the variability implied from stellar chemistry.

To understand what type of rock these melt compositions would correspond to, Fig. 4 shows the same results in terms of the total alkali-silica classification for volcanic rocks. If most rocky exoplanets have olivine-pyroxene upper mantles, then their partial melts at fixed 30% melt fraction will produce roughly basaltic-andesitic crusts, similar to the Martian highlands, with an average $SiO_2$ content of $\approx$55 wt%.

### 3.2.1 Melt Fractions and Crust Thickness

What controls the average melt fractions in convecting mantles, and is it reasonable to consider a single representative value for all planets? There is an upper limit to melt fractions. Laboratory experiments suggest that solid-liquid mixtures behave as liquids once the melt fraction exceeds a critical threshold, at which viscosity drops sharply (Arzi 1978). This sudden change in viscosity is mainly caused by the way solid particles connect with each other.

Below the critical melt fraction, solid particles remain interconnected, forming a crystal mush whose viscosity is governed by the solid matrix. Above this threshold, the solid matrix disaggregates, crystals become suspended in the melt, and the viscosity is controlled primarily by the melt phase. The critical melt fraction is poorly constrained and may range from 20 to 80%, depending on crystal geometry and strain rate (Costa et al. 2009). However, a commonly used value is $\sim$ 40%, corresponding to the porosity of a matrix of interconnected spherical grains (Solomatov 2007). This threshold therefore provides an approximate upper limit on the melt fraction at which partially molten rocks remain mechanically coherent, and hence on the conditions under which partial melt extraction remains viable. At Earth’s mid-ocean ridges, the production of new basaltic crust is associated with melt fractions of up to $\sim$20% (Niu 1997). This melt fraction would be associated with a certain excess temperature above the solidus, which, to an extent, may be self-regulated in the long term, given that melting itself can be an efficient cooling mechanism (Lourenço et al. 2016; Seales et al. 2022).

In particular for planets without mid-ocean ridges, where the convecting mantle cannot ascend nearly to the surface, the thickness of the crust affects how much melt can be produced below it, as well as how efficiently this melt is extracted. Thinner crusts promote the extrusion of mantle-derived melts at the surface (e.g., Head and Wilson 2017). To complicate the picture, crust thickness is the result of previous melting history, whilst the composition of the mantle can affect the amount and rate of magma produced over time, which in turn affects the crust thickness. For example, a mantle with more FeO would have a lower melting temperature (Hirschmann 2000). Wade et al. (2017) and Dyck et al. (2021) modelled the crust thickness and composition of Mars and super-Earth exoplanets, showing that crusts become thicker and more olivine-rich with increasing mantle FeO content and decreasing surface gravity.

Further, the thickness of the crust is important for its very-long-term preservation in that thick crusts are buoyant and difficult to subduct (van Hunen and Moyen 2012). However, the thickness of a basalt crust may be limited by the basalt-to-eclogite transition, which may occur at pressures around 1 GPa depending on the temperature structure of the crust. Eclogite is denser than typical mantle peridotite rocks. This makes the base of the crust negatively buoyant, leading to delamination (e.g., Lourenço et al. 2026, this collection). Moreover, crust — the uppermost layer of the planetary interior based on a chemical distinction — at depths greater than the base of the lithosphere — the uppermost layer based on a mechanical distinction — is subject to erosion by mantle convection. In hotter mantles, the rigid lithosphere layer is expected to be thinner; consequently, the maximum crustal thickness is likely limited to approximately the depth of the lithosphere.

Do hot (but not molten at the surface) rocky exoplanets orbiting close-in to their stars also have hotter mantles, with greater melt fractions? If this were true, we might systematically expect more ultramafic crusts around irradiated bare rock planets. We can answer this question by considering a simple steady-state thermal model for a stagnant lid planet. Raising the surface temperature will reduce the temperature difference between the surface and the interior, decreasing the heat flow out of the mantle, and eventually resulting in a thinner lid — which will in turn counteract that decrease in heat flow. Therefore, the cooling rate will remain roughly the same. The non-linear dependence of the cooling rate on interior temperature, melt fraction and viscosity will likely buffer the extent of mantle melting.

In summary, there is no clear foundation for knowing the typical mantle melt fraction of an exoplanet *a priori*. Considering a fixed melt fraction across planets allows us to estimate a “minimum compositional variability”. In principle, plausible values of melt fractions could be informed by mantle convection models of different tectonic modes.

### 3.3 Processes on Airless Surfaces

A planet does not need an atmosphere for its near–surface layers to change in composition and/or texture over time. While “bare” rock planets in the Solar System tend to be small and presently volcanically inactive (e.g., Mercury and the Moon, though not Io), Earth-sized planets are expected to cool less rapidly, resulting in prolonged near surface magmatism, expelling heat and reworking the crust (e.g., Kite et al. 2009; Ortenzi et al. 2020; Unterborn et al. 2022; Lourenço et al. 2026, this collection). Regardless of the duration of magmatism, however, these airless worlds are subject to the harsh space environment: from early bombardment by planetesimals to micrometeorites and cosmic rays that chemically and physically alter the surface (“space weathering”). On planets experiencing both magmatism and (micro)meteorite bombardment, these two processes compete to determine the surface’s crater retention age at any given point in time. Indeed, crater spatial density has long been used as a proxy for surface age on Solar System bodies.

More magmatically-active worlds, like Io, have fresher surfaces, resetting any signs of weathering both physical (e.g., regolith texture) and chemical (e.g., darkening). For worlds with less endogenically active surfaces such as the Moon and Mercury, space weathering principally darkens and reddens surface materials through the formation of nanophase iron from micrometeorite impact melt, noticeable in the visible/NIR reflectance even at abundances of a few weight percent (e.g., Lucey and Riner 2011), and by irradiation by the solar wind (e.g., Hapke 2001; Domingue et al. 2014). This surface modification accounts for the phenomenon of rayed craters, such as Tycho on the Moon and Hokusai on Mercury — craters from which relatively bright rays emanate, where ejecta has kicked up and reworked the upper darkened layer of regolith to reveal the “fresher” less-weathered surface materials below. Similar surface darkening occurs on asteroids within a few AU of the Sun, as well (Pieters and Noble 2016). It has also been proposed that incoming micrometeorites may deposit foreign, possibly dark material (Syal et al. 2015). The detailed effects of space weathering on airless bodies are somewhat well understood for the Moon and arguably for Mercury, but are much less well characterized for asteroids beyond the snow line and/or those that are volatile rich. At any rate, Mercury represents the best example (that is, largest) in the Solar System of an airless, rocky world subjected to the effects of stellar irradiation and micrometeorite bombardment. It is interesting that, although both the Moon and Mercury appear to have been darkened by space weathering, the surfaces of these worlds differ notably in chemical composition (and in particular their iron content). The extent to which this difference is intrinsic to the planets’ starting compositions, or due to the effects of space weathering, remains to be fully understood.

Although rocky bodies in the Solar System are dominated by igneous surfaces, it is possible that an unknown exoplanet has experienced an exotic geologic history. We understand “crust” as a consequence of chemical differentiation, but a planet may experience surface alteration by other processes, which are not understood. For example, a metallic core of a rocky planet, if stripped of its overlying silicate mantle, may or may not have a “crust.” The possibility that many rocky exoplanets may be former sub-Neptunes which have lost massive hydrogen atmospheres (Rogers and Owen 2021) presents another rich and little-explored area for future investigation into what their bare surfaces would look like.

There is one more major surface unit outcome we might consider, albeit one for which there is no (at present, at least) Solar System cognate. It is possible that Venus once possessed oceans (e.g., Way et al. 2016), before losing that liquid water to evaporation and photodissociation upon entering a runaway greenhouse state at some point earlier in its history (Way and Del Genio 2020). While this scenario is subject to debate (Turbet et al.

2021), should it have occurred, then by analogy with Earth we might expect vast evaporite deposits to remain behind, at least until burial by ongoing volcanism (Wood and Amsbury 1986). Dry evaporites are relatively spectrally bright (Craft and Horel 2019), such that large (region- to hemispherical-scale evaporite deposits) could meaningfully increase the albedo of the surface of a world transitioning from being habitable to being anything but.

If there is one lesson we have learned from the first few decades of exoplanet research, it is that the Solar System does not always teach us what to expect. We are unlikely to be able to completely rule out certain surface types *a priori*, even apparently contrived or unlikely ones. On the other hand, the ubiquity of basaltic secondary crusts in the Solar System (including on the Moon) suggests that we ought not be surprised if this rock type turns out to be common on rocky worlds generally (Byrne et al. 2026, this collection).

## 4 Observables for Hot Rocky Exoplanets

Transits, secondary eclipses (or occultations), and phase curves are all used to study rocky exoplanets (Seager 2010, see also Fig. 5). For hot rocky planets orbiting M dwarfs, the timescales of these signals are short, lasting on order of $\sim$30 minutes to 2 hours for transits and secondary eclipses, while phase curves last as long as the planet’s orbital period, ranging from $\sim$10 hours to several days for worlds with equilibrium temperatures between 300–1000 K. Rocky planets in habitable-zone orbits around mid-M stars have periods of $\sim$25 days (e.g., LHS 1140b Dittmann et al. 2017; Cadieux et al. 2024).

Given the efficiency with which rocky planets around M-dwarfs can be observed (Nutzman and Charbonneau 2008; Triaud et al. 2013), all three observing techniques—transits, eclipses, and phase curves—are readily applied, however, as shown in Fig. 5, each provide a different set of observables and there are trade-offs to each technique. There are additional choices to be made over whether or not spectroscopic or photometric measurements are most appropriate. Spectroscopic measurements can more robustly detect the spectral signatures of key atmospheric species or surface compositions, but are inherently lower signal-to-noise as light has to be spread over more wavelength channels. Photometry (or heavily-binned spectro-photometry) allows for higher signal-to-noise measurements, but results in a single data point in a given bandpass. Whether or not to use spectroscopy or photometry is set by the signal-to-noise needs of the scientific experiment, as well as the wavelength coverage and capabilities of the instrument used.

The first, most basic question to answer with our observing techniques is whether or not rocky planets orbiting M dwarfs can retain atmospheres. To this end, as discussed in Sect. 2, extensive searches for atmospheres in transmission, emission, and phase curves, both with wavelength-dependent spectroscopy and single-band photometry, have attempted to detect atmospheric signals. As discussed in Sect. 2, to-date no unambiguous atmospheric detection has been delivered for an M dwarf rocky planet under moderate irradiation. Meanwhile, several highly irradiated small planets around both M and G dwarfs are found to potentially have atmospheres outgassed from magma oceans (Hu et al. 2024; Teske et al. 2025; Snellen et al. 2026), and they could represent an emerging trend of lava worlds with atmospheres, although these planets’ bulk densities suggest a significant non-rocky component.

One explanation for the lack of a definitive rocky planet atmospheric detection is an inherent bias in where we are looking. The M-dwarf rocky planets most amenable for atmospheric searches are those on close-in orbits with high equilibrium temperatures, and so they are also the most likely to have lost atmospheres due to high-energy radiation from the host star. One concept that seeks to organize bodies into whether or not they have atmospheres is the Cosmic Shoreline (Zahnle and Catling 2017; Pass et al. 2025; Ji et al. 2025; Berta-Thompson et al. 2025). Fig. 6 reproduces the Zahnle and Catling (2017) Solar System Cosmic Shoreline with M-dwarf rocky exoplanets from Pass et al. (2025) shown for reference. When plotting the high-energy irradiation against escape velocity for Solar System bodies, a power line can be drawn dividing those objects with atmospheres (e.g., the gas giants, Earth, and Venus) from those without (e.g., Mercury, the Moon, asteroids). Mercury, with its vanishingly low surface pressure atmosphere ($10^{-12}$ bar), lies above the dividing line.

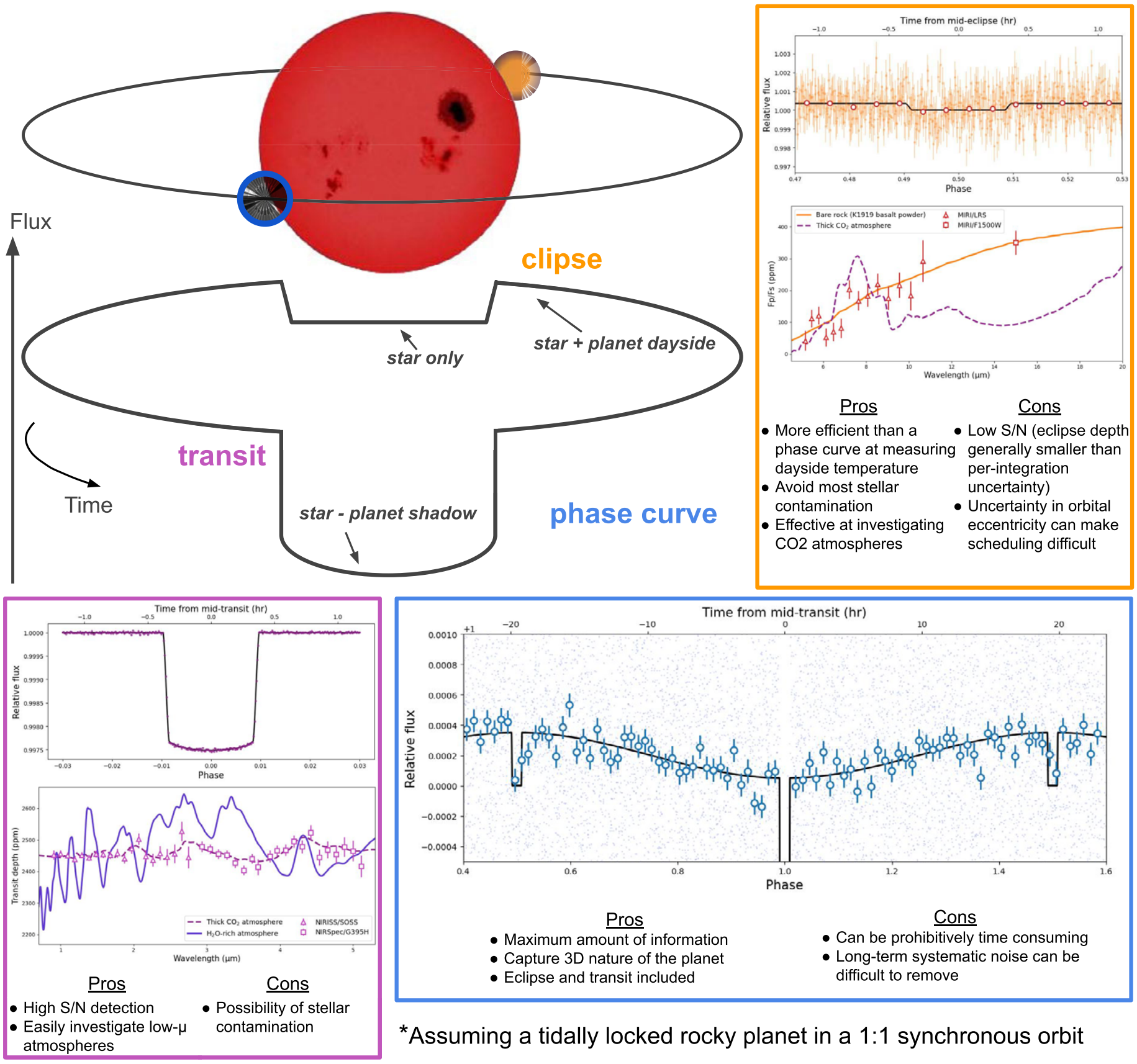

**Fig. 5** Examples of observations of transiting rocky exoplanets —- from transits (purple), eclipses (orange), and phase curves (blue) — and how they are used to investigate possible atmospheres. Included are brief comments on the pros and cons of each technique. Lightcurves generated with `batman` (Kreidberg 2015); transmission and emission models generated with `platon` (Zhang et al. 2019, 2025)

While the cosmic shoreline appears to extend right through the exoplanet population (Zahnle and Catling 2017), if and how to best extrapolate the Cosmic Shoreline to M-dwarf systems is unclear due to a multitude of factors including divergent stellar evolution between stars of different types and stochastic outcomes between systems. Critically, M dwarfs experience inherently different high-energy histories than Sun-like stars, and persist in exhibiting increased high-energy output relative to their bolometric fluxes relative to

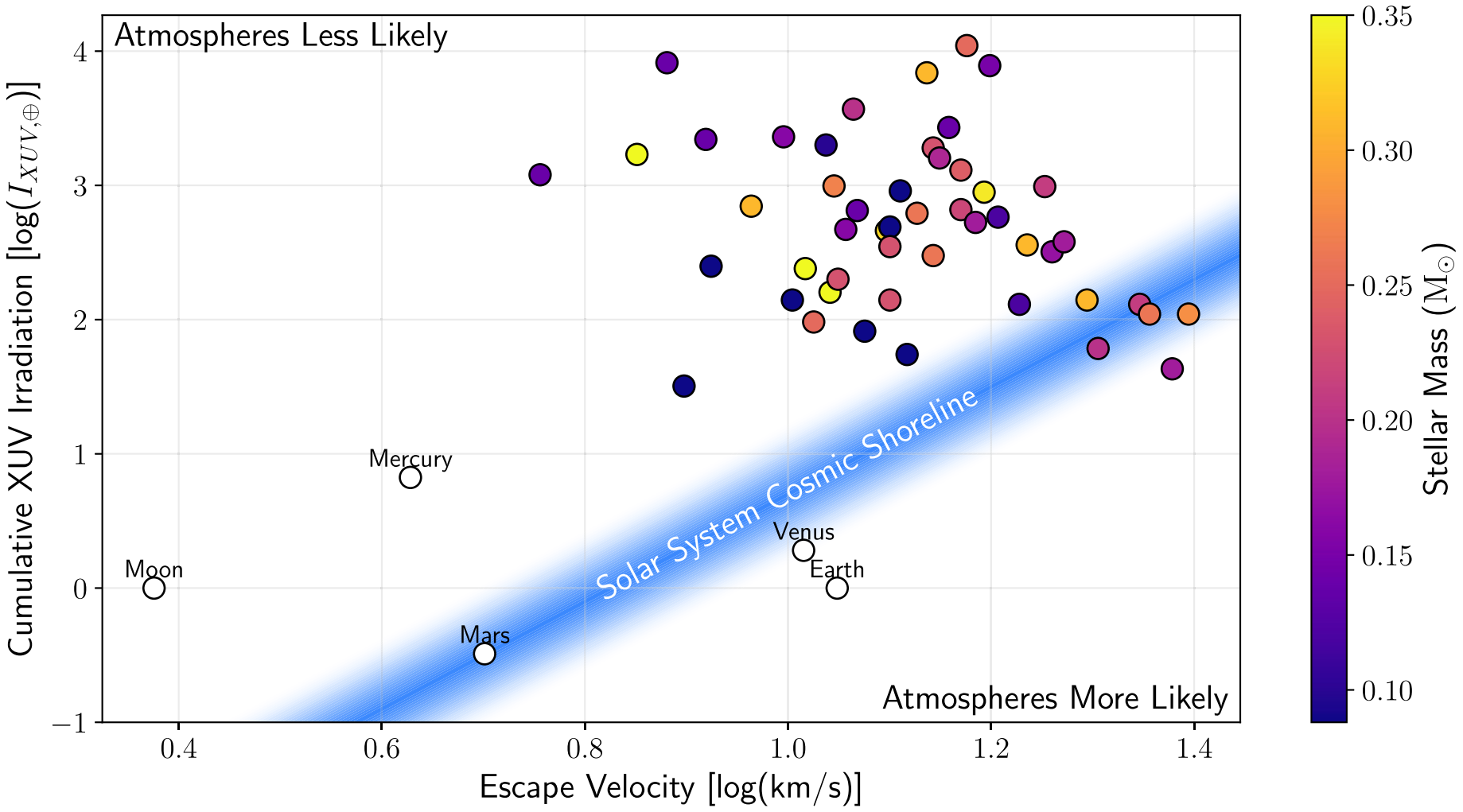

**Fig. 6** The cosmic shoreline separates Solar System bodies that have atmospheres from those that do not, but remains an open question and hypothesis for the M-dwarf rocky exoplanet population. Rocky exoplanets are shown as points colored by stellar mass as a function of their cumulative stellar XUV irradiation and escape velocity (data from Pass et al. 2025). Solar System planets are shown for reference, with Mars resting on the shoreline

Sun-like stars. This makes the current and historic high-energy environments of rocky exoplanets orbiting M dwarfs highly uncertain, but they most likely experience higher energy radiation than exoplanets orbiting FGK stars receiving equivalent bolometric flux (France et al. 2020). Therefore, on the one hand, some theoretical studies predict that rocky planets cannot retain atmospheres at all in the presence of M-dwarf hosts (e.g., Van Looveren et al. 2025). On the other hand, remaining uncertainties associated with atmospheric escape, planet formation in M dwarf systems, and rocky planet interior compositions leave open the possibility of atmospheric replenishment from comparatively vigorous volatile de-gassing (e.g., Kite and Barnett 2020). The cosmic shoreline remains a testable hypothesis for the rocky exoplanet population as it remains to be seen whether a clean divide exists between atmosphere-bearing and airless exoplanets, and if so, what actually drives the functional form of the divide.

While the natural first question to answer is whether or not a given rocky M dwarf planet possesses an atmosphere, depending on the answer to that question, a set of rich follow-up questions emerge that probe the nature of these alien worlds. In the remainder of this section, we discuss the following science cases/questions, and review the observables that are capable of advancing these testable hypotheses over the next decade:

1. Atmosphere vs Airless: Testing the Cosmic Shoreline in M dwarf Systems. Is the cosmic shoreline borne out in M dwarf systems? How is it similar/different from what we see in the Solar System? What processes and characteristics sculpt the atmospheric demographics along the cosmic shoreline? This is the focus of Sect. 4.1.
2. Are basalt surfaces common? Or are there outliers, and what does this mean? Can we tell the difference between felsic crusts (or other higher albedo surfaces) and a tenuous detectable atmosphere? This point is the focus of Sect. 4.2.

3. Bucking the trend. Can atmospheres be sustained on highly irradiated planets that host magma oceans and form outgassed atmospheres? This question is briefly discussed in Sect. 4.3, but is largely left as the focus of future dedicated discussions.

## 4.1 Testing the Cosmic Shoreline: On Distinguishing Between “Airless” Surfaces and Atmospheres

The question of which rocky planets around M dwarfs possess atmospheres and how the balance between atmospheric escape and degassing shapes the whole population of small M dwarf planets has gained significant attention with JWST. As discussed above, the Cosmic Shoreline (Fig. 6) is a hypothesis to predict atmospheric retention based on a planet’s escape velocity and incident radiation received from the star (Zahnle and Catling 2017). While escape velocity requires precise mass and radius knowledge, these parameters can be measured for transiting planets using radial velocity and transit observations. The incident light received from the star is more complicated and has been presented numerous ways in the literature, including the bolometric flux (e.g., Zahnle and Catling 2017; Moran et al. 2023), XUV flux, the XUV flux integrated over the age of the system (Pass et al. 2025, and Fig. 6), and the integrated XUV flux including flares. The Solar System trend from Zahnle and Catling (2017) works with any of these formulations, but each makes a different prediction for the cosmic shoreline in M dwarf systems, where high XUV luminosities now, and even more so in each star’s past, dictate the escape mechanism and history and challenge the presence of atmospheres. Therefore, identifying or ruling out atmospheres on certain planets in M-dwarf systems allows us to leverage the population to probe the processes of atmospheric escape and replenishment from the interiors of such worlds (Ih et al. 2026).

### 4.1.1 Observational Diagnostics of Atmospheres and Surfaces

Atmospheres and surfaces imprint themselves on observables in complementary ways. Atmospheric absorption and scattering produce wavelength-dependent features in transmission and emission spectra, while atmospheric circulation alters the dayside brightness temperature and day–night contrast. In contrast, exposed rocky surfaces influence current observables primarily through their Bond albedo and unique mid-infrared emission spectra. To offer greater context around the crucial constraint of atmosphere versus no-atmosphere, below we discuss what astronomers actually mean by “airless”, and review the observational characteristics of atmospheres and exposed planetary surfaces that must be assessed.

**What Is Meant by “Airless”? Thin Atmosphere Limits** In the context of JWST observations of rocky exoplanets, “airless” is typically an observational statement rather than a literal claim that no gas is present. A planet may possess a thin, compact, cloudy, or weakly absorbing atmosphere and still appear indistinguishable from a bare rock with current data. Thus, an “airless” interpretation should generally be read as meaning that the observations do not require an atmosphere thick enough to measurably redistribute heat, or opaque enough to produce detectable spectral absorption. This distinction is essential for testing the Cosmic Shoreline as JWST is most sensitive to separating thick, Venus-like atmospheres from bare or thin-atmosphere rocky planets, while Mars-like atmospheres and some Earth-like atmospheres remain difficult or impossible to address observationally at present (Greene et al. 2023; Zieba et al. 2023b; Weiner Mansfield et al. 2024b; Xue et al. 2024; Meier Valdés et al. 2025; Fortune et al. 2025; Allen et al. 2025; Holmberg et al. 2026).

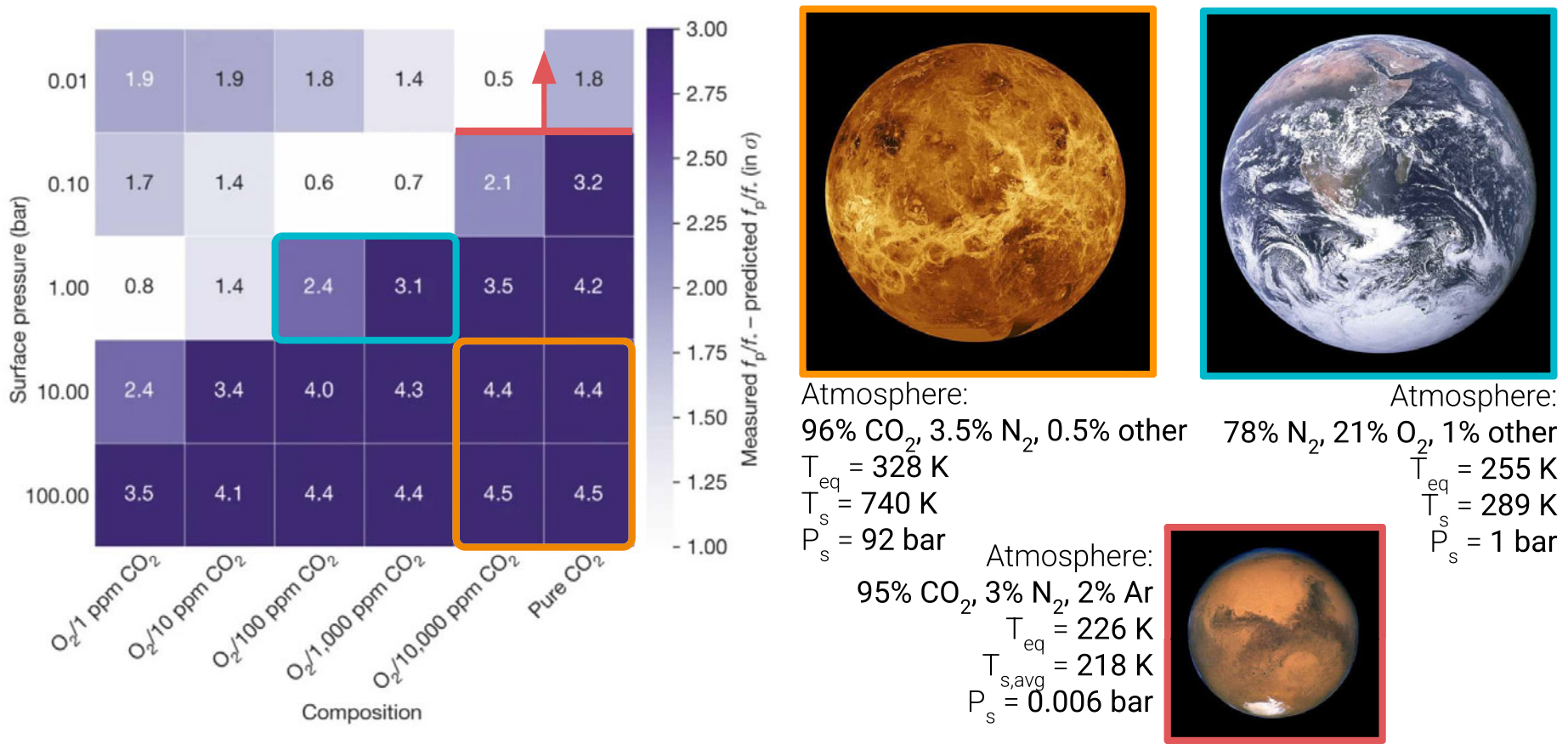

**Fig. 7** Left: A grid of forward models by Zieba et al. (2023b) to determine which atmospheres were allowed or ruled out by the measured thermal emission of TRAPPIST-1 c at 15 μm with JWST/MIRI. The models are $CO_2$–$O_2$ mixtures at different surface pressures. Higher numbers in the grid, and darker shades of purple, correspond a higher level of confidence with which the data can rule out that model. Figure adapted from Zieba et al. (2023b); reproduced with permission. Right: We highlight the areas of the grid that correspond to the three atmosphere-bearing rocky planets in the Solar System. Zieba et al. (2023b) confidently rule out a Venus-like atmosphere (orange annotations) on TRAPPIST-1 c, but an Earth-like (blue annotations) one is allowed. A Martian-like atmosphere (red annotations) has such low surface pressure that it is not represented on the grid, and can not be addressed by the data. Even with high-quality data from JWST, many rocky planet atmosphere scenarios cannot be addressed

Atmospheric sensitivity limits are set partly by instrumentation and partly by atmospheric physics. The photon-collecting area of our telescopes, the throughput of our instruments, and their wavelength coverage and resolution limit what kinds of rocky exoplanet atmospheres we can confidently detect or rule out. A more fundamental limit is the spectroscopic opacity of key atmospheric molecules. For example, $CO_2$ has strong absorption features at multiple wavelengths in the near- and mid-infrared, motivating observations designed to target those bands. In contrast, $N_2$ is spectrally inactive at most wavelengths and difficult to detect in exoplanet atmospheres, even when it makes up the bulk of the atmosphere (although not impossible, see Schwieterman et al. 2015, for more details). Since we do not know in advance what an atmosphere is made of, the optimal observing strategy—including whether to search in transmission, thermal emission, or both—depends on the target, the expected signal-to-noise, and the range of atmospheric scenarios we hope to test.

TRAPPIST-1 c provides a useful example. Zieba et al. (2023b) measured the planet's dayside brightness temperature at 15 μm with JWST/MIRI (see also, Ducrot et al. 2027 in this collection) and compared the result to a grid of $O_2$–$CO_2$ atmosphere models spanning surface pressures from 0.1–100 bar (Fig. 7). At 15 μm, $O_2$ is not spectrally active and therefore acts as a high mean molecular weight filler gas, effectively analogous to $N_2$. Although every model in the grid contains an atmosphere, not every atmosphere produces an observable difference from the maximum-temperature, zero-redistribution blackbody case. With four secondary eclipses, corresponding to 18 hours of JWST time, the data cannot rule out a 1-bar atmosphere with 100 ppm $CO_2$, the grid bin most similar to Earth. However, increasing the $CO_2$ abundance to 1,000 ppm in a 1-bar atmosphere produces enough absorption to be ruled out at $> 4\sigma$, and the Venus-like case of 100 bar of pure $CO_2$ is ruled out at $4.5\sigma$.

This example illustrates that JWST can strongly reject some thick or $CO_2$-rich atmospheres, but not all atmospheres.

The same logic applies more generally. Thermal emission observations are most sensitive to atmospheres with surface pressures of order $\gtrapprox$1–10 bar that contain spectrally active species with strong opacity in the observed bandpasses. Water-rich atmospheres may also produce broadband greenhouse absorption, but detecting water-rich atmospheres requires small error bars and/or broad wavelength coverage to distinguish them with confidence. The most straight-forward way to shrink error bars it to repeat observations in the same mode and then combine them. However, there are diminishing returns to simply repeating the same eclipse measurement. If photon noise dominates, eclipse-depth uncertainty decreases as the square root of the number of observations. Efficient observing strategies therefore require selecting wavelength regions and targets where plausible atmospheres differ most strongly from the airless case. Repeating observations in multiple wavelength regions can strengthen the results. Spectroscopic observations with instruments such as MIRI/LRS can capture data from 5–12 μm simultaneously. Wavelength-dependent eclipse depths are less susceptible to offsets between photometric bands, which can come about from uncertain stellar parameters or systematic effects.

Thermal emission alone also has an important degeneracy: a shallow eclipse can be caused by atmospheric heat redistribution, but also by a high-albedo surface that absorbs less stellar radiation. This is why a low dayside brightness temperature is best interpreted together with transmission spectroscopy, emission spectroscopy, or a phase curve. A practical observational pathway is for detections of shallow secondary eclipses (relative to the expectation for a no-circulation rocky planet) to motivate more intensive follow-up at other wavelengths that can measure emission, transmission, or phase curves (Mansfield et al. 2019; Koll et al. 2019; Ih et al. 2026). Conversely, population-level reconnaissance can strengthen individual interpretations. As more hot rocky exoplanets are found near the maximum temperature expected for zero albedo and zero heat redistribution, the evidence mounts that many such worlds are genuinely bare or have only thin atmospheres. Atmospheric escape models in the high-XUV environments of M dwarfs provide an additional line of evidence, often showing that thin atmospheres may be stripped over system lifetimes (Diamond-Lowe et al. 2024; Weiner Mansfield et al. 2024b; Van Looveren et al. 2025). Such modeling can convert an observationally allowed thin atmosphere into a physically less likely scenario.

Transmission spectroscopy offers a complementary view to thermal emission. Because it measures wavelength-dependent absorption as the planet passes in front of its host star, transmission spectra can be sensitive to cooler planets and vertically extended atmospheres that are observationally non-unique in thermal emission. It is widely capable of ruling out extended $H_2$–He primordial atmospheres on small exoplanets (de Wit et al. 2016, 2018; Garcia et al. 2022; Moran et al. 2023; Alderson et al. 2024; Scarsdale et al. 2024; Adams Redai et al. 2025), and tentative atmospheric detections and constraints have been reported (Banerjee et al. 2024; Gressier et al. 2024; Cheverall et al. 2026). However, transmission spectroscopy has its own ambiguities. Stellar heterogeneities can imprint spectral structure through the transit light-source effect (Rackham et al. 2018), and a flat transmission spectrum is not unique as it may indicate a bare rock, a high-MMW compact atmosphere, or a cloudy/hazy atmosphere whose spectral features are muted (e.g., Fortney 2005; Kreidberg et al. 2014; Lustig-Yaeger et al. 2023; Rackham et al. 2018, 2019; Lim et al. 2023). Distinguishing a cloudy atmosphere from a bare rock can require many observations (e.g., Lustig-Yaeger et al. 2019), which are difficult to justify for many hot rocky planets unless another observable, such as a shallow secondary eclipse, already suggests an atmosphere.

The difficulty of transmission spectroscopy for compact secondary atmospheres is illustrated by LHS 475b in Fig. 8. Even for an Earth-sized rocky planet orbiting an M dwarf,

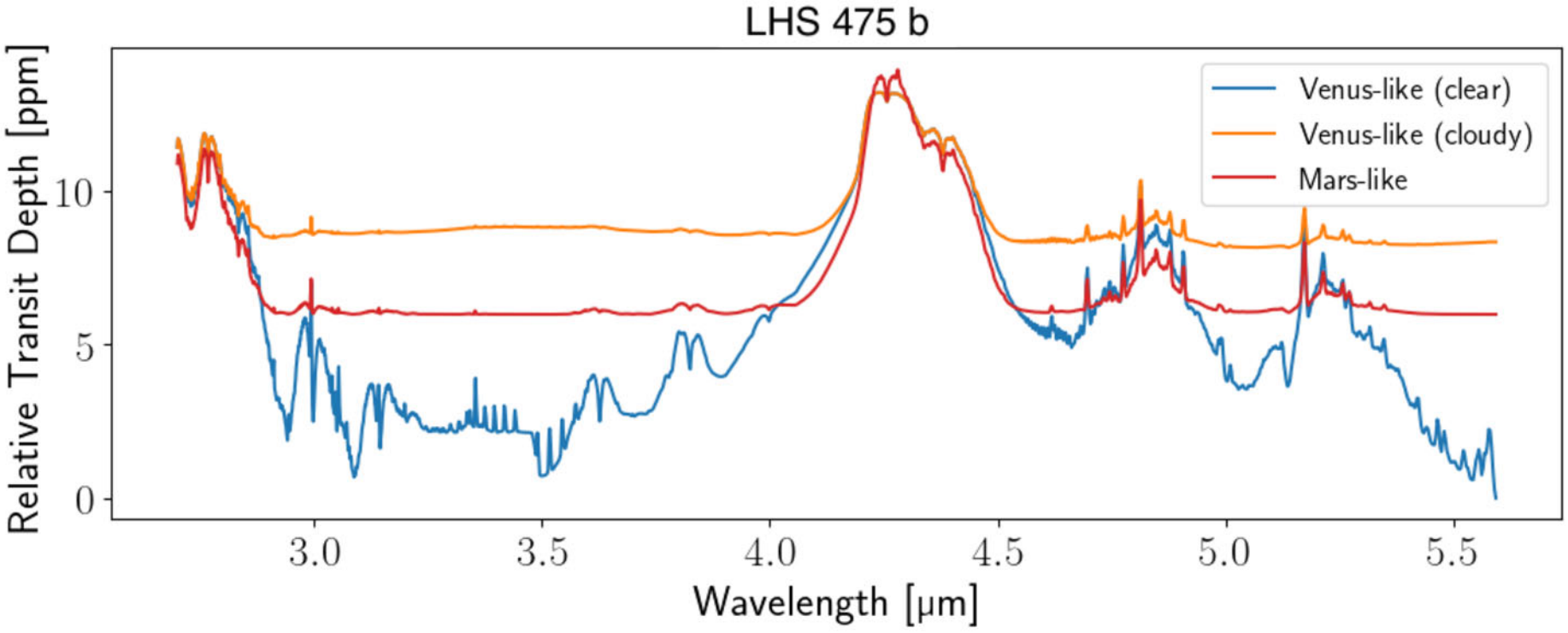

**Fig. 8** Venus and Mars exemplify atmospheres that are difficult to detect using transmission spectroscopy. LHS 475 b is an Earth-radius, rocky planet transiting an M3 dwarf (Lustig-Yaeger et al. 2023; Ment et al. 2024) shown here with theoretical transmission spectra assuming a clear Venus-like atmosphere (blue), cloudy Venus-like atmosphere (orange), and a thin Mars-like atmosphere (red). All three models are high mean molecular weight (MMW; 43 amu) compact atmospheres that share the 4.3 μm $CO_2$ band, which varies in strength between $\sim 5 - 10$ ppm depending on the pressure level of the cloud deck (cloudy Venus-like) or solid surface (Mars-like). Detecting these atmospheres is challenging in transit because the atmosphere has a small scale height and a relatively small mass of atmosphere extends above the cloud/surface. Thus, $CO_2$ atmospheres produce small absorption features that fall below JWST's precision for typical observing campaigns (e.g., Lustig-Yaeger et al. 2023)

Venus-like and Mars-like high-MMW $CO_2$ atmospheres produce transmission features of only $\sim$5–10 ppm (Lustig-Yaeger et al. 2023). Typical JWST transmission spectrum precisions for such targets are closer to $\sim$20–50 ppm (Lustig-Yaeger et al. 2023; Alderson et al. 2024). Thus, a flat transmission spectrum does not necessarily mean no atmosphere; it may simply mean that any atmosphere present is too compact, too cloudy, or too weakly absorbing to detect.

Despite not knowing in advance what putative rocky exoplanet atmospheres are made of, the emphasis on $CO_2$ in many observing campaigns (as highlighted in Fig. 7 and Fig. 8) is well motivated. Extensive predictions have been made for possible atmospheric compositions of rocky exoplanets around M dwarfs and their observables in transmission and emission spectra. The TRAPPIST-1 system, with seven known transiting rocky planets spanning equilibrium temperatures from 170–400 K (Gillon et al. 2017), has been a particularly important test case for atmospheric possibilities (e.g., Turbet et al. 2020), model intercomparisons (e.g., Fauchez et al. 2020; Turbet et al. 2022; Sergeev et al. 2022; Fauchez et al. 2022), and observing strategies (Morley et al. 2017; Lustig-Yaeger et al. 2019; Greene et al. 2023). Predicted atmospheres span thin to thick cases: early water loss can drive oxygen build-up and highly oxidized atmospheres (Schaefer et al. 2016; Lincowski et al. 2018); post-magma-ocean atmospheres may be thick, oxidized, and rich in $CO_2$ and $H_2O$ (Barth et al. 2021; Carone et al. 2025); and reduced atmospheres rich in $CH_4$ and CO are generally less likely outcomes (Ranjan et al. 2025), unless produced by extensive volcanism (CO favored) or biogenic processes (CO disfavored; Wunderlich et al. 2020; Meadows et al. 2023). See Maurel et al. (2025), Ducrot et al. (2027, this collection) for more details about possible atmospheres in the TRAPPIST-1 system. Although other M-dwarf systems may follow different evolutionary paths, $CO_2$ remains ubiquitous in atmospheric predictions and in the atmospheres of Solar System rocky planets, making it a natural first molecule for JWST searches.

Current observations cannot determine whether every rocky exoplanet is literally airless, as we think of for the Moon and Mercury. A Mars-like 6 mbar $CO_2$ atmosphere would be essentially invisible to present transmission and emission programs: its transmission features are too small (Fig. 8), and it lacks enough infrared opacity and mass to significantly cool the dayside (Fig. 7). An Earth-like atmosphere can also be difficult to address depending on its $CO_2$ abundance, clouds, and the target system. By contrast, thick, $CO_2$-rich, Venus-like atmospheres are often within reach and can sometimes be confidently ruled out. Therefore, in the JWST era, discussions of “airless” hot rocky exoplanets, usually refer to planets for which current data rule out, or at least do not require, atmospheres thick enough to produce detectable absorption features or efficient day–night heat redistribution.

#### 4.1.2 Parallel Diagnostics & Contextual Clues

Beyond the more traditional diagnostics of exoplanet atmospheres and surfaces, additional diagnostics have been proposed that offer direct or indirect contextual clues that are relevant to the study of hot rocky exoplanets. Below we discuss potential transient atmospheres that may exhibit variability, proposed sensitivity to exospheres, and pathways to measuring interior compositions in circumstances when rocky material is directly exposed or destroyed.

**Atmospheric Variability & Transient Atmospheres** Atmospheric variability has been studied extensively for large exoplanets where atmospheric instabilities can cause time-variable observables (e.g., Rauscher et al. 2007; Komacek and Showman 2020). In addition, atmospheric variability for small exoplanets, due to weather patterns (e.g., May et al. 2021) or episodic transient atmospheric states (e.g., Patel et al. 2024), may produce time-variable signals that indicate the presence of an atmosphere. However, this will not always be easy or straightforward to interpret. May et al. (2021) used GCM simulations of the exoplanet TRAPPIST-1e to show that water cloud variability in a habitable Earth-like atmosphere would play a minimal role in the observable characteristics of the planet when stacking multiple transits. With JWST observations of TRAPPIST-1e and other planets in this system well underway (for a review of the TRAPPIST-1 system, see Ducrot et al. (2027), in this collection), it is evident that any planetary variability would also need to be identified in the presence of time variable stellar contamination (e.g., Lim et al. 2023), as also discussed in May et al. (2023) for discrepant visit measurements of the super-Earth GJ 1132b. Thus, variability in transmission spectra due to stellar contamination will typically exceed any atmospheric variability for small planets, severely complicating and limiting the use of atmospheric variability as a probe of a secondary atmosphere’s presence.

Hot rocky exoplanets may also possess a transient atmosphere that could be produced via episodic production via evaporation or volcanic outgassing followed by condensation to the surface or complete atmospheric loss to space. The highly irradiated planet 55 Cnc e may possess an outgassed atmosphere with high variability based on variable but uniformly low eclipse depth measurements (Patel et al. 2024), an emission spectrum tentatively suggesting CO or $CO_2$ in the atmosphere (Hu et al. 2024), and theoretical modeling (Crida et al. 2018; Heng 2023). Additional observations are needed to refine our understanding of 55 Cnc e and other possible variable atmospheres on rocky exoplanets (Snellen et al. 2026; Holmberg et al. 2026; Cherubim et al. 2026).

**Exospheres** A subtlety to atmospheric reconnaissance on small exoplanets is that even planets without gravitationally bound atmospheres can host rarefied, collisionless gaseous envelopes known as exospheres. Exospheres may be supplied either from the uppermost, collisionless layers of a bound atmosphere above the exobase or directly from a solid or molten

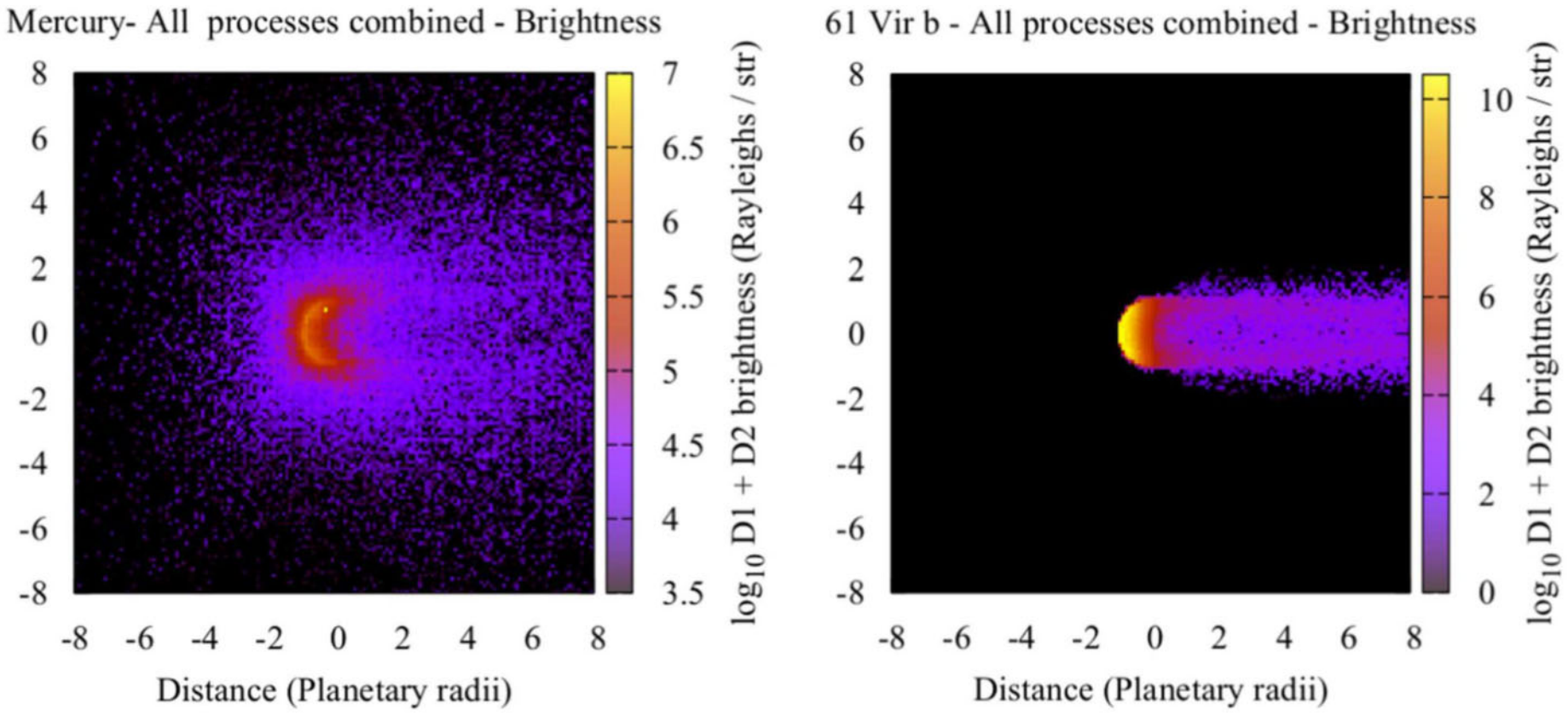

**Fig. 9** Simulated sodium exospheres for Mercury (left) and the hot rocky exoplanet analogue 61 Vir b (right), a $\sim 5\,M_{\oplus}$ planet orbiting a G3V star at 0.05 AU. Surface release driven by solar wind sputtering, micrometeorite impacts, and desorption processes produces extended neutral envelopes. Owing to its stronger gravity and higher stellar irradiation, the modeled exosphere of 61 Vir b is denser and more compact near the planet while forming a longer, more confined tail than Mercury's. These examples illustrate how exosphere morphology may vary with planetary gravity and star–planet separation for hot rocky exoplanets. Adapted from Yoneda et al. (2017) (their Figs. 3 and 5; ©AAS), reproduced with permission

surface. Solar System analogs demonstrate that rocky planetary surfaces can sustain detectable exospheres through surface release and non-thermal escape processes (e.g., Mura et al. 2011). Mercury provides a classic example with its surface-bounded exosphere dominated by Na, K, Ca, and Mg produced by solar wind sputtering, micrometeorite impacts, and photon-stimulated desorption (e.g., Potter and Morgan 1985; Killen et al. 2007; Mura et al. 2011; Yoneda et al. 2017, 2021). Escaping atoms can form extended structures and tails observable in resonance lines such as Na I (Schleicher et al. 2004). Simulations show that similar processes operating on hot rocky exoplanets could produce exospheres with morphologies and densities that differ from Mercury depending on planetary gravity and stellar irradiation (Fig. 9; Yoneda et al. 2017). Similarly, the Moon hosts a variable exosphere containing H, $H_2$, He, Ar, and Na (e.g., Johnson 1971; Hodges 1973; Stern et al. 2013). These analogs motivate extending similar detection techniques to rocky exoplanets using transit spectroscopy in strong optical or UV lines (e.g., H, Na, He).

Secure detections of exospheres around hot rocky exoplanets remain elusive. Searches for Na and $Ca^+$ absorption in the transits of 55 Cnc e produced only tentative signals (Ridden-Harper et al. 2016), while subsequent observations of the He 1083 nm line yielded non-detections (Zhang et al. 2021; see also Ehrenreich et al. 2012 for a non-detection in Ly$\alpha$). Models predict that silicate vaporization on highly irradiated planets could generate mineral-rich vapor envelopes containing species such as Na, O, $O_2$, and SiO (e.g., Schaefer and Fegley 2009; Miguel et al. 2011; Kite et al. 2016; Zilinskas et al. 2022, 2023), while escape and space-weathering processes may shape their geometry and observability (e.g., Yoneda et al. 2017; Perez-Becker and Chiang 2013; Ito and Ikoma 2021).

In principle, the elemental composition of an exosphere can provide clues to distinguish between escape from a volatile atmosphere and release of atoms and molecules (sublimation) and dust-lifting (sputtering) from a rocky surface, but these source pathways can also produce overlapping species. Relative enrichment in volatile species (e.g., H, C, N, O) may trace atmospheric escape, while heavy, refractory species (e.g., Na, K, Ca, Mg, Si, Fe) may point to surface erosion (e.g., Lammer et al. 2022). However, surface-bounded exospheres may contain light species and silicate vapor atmospheres may contain abundant refractory species, so elemental composition alone may not reliably disambiguate these cases without additional observational context and models of atmosphere–surface exchange. Although challenging to detect with current instruments, exospheres represent a potential pathway for constraining the source materials and escape processes of otherwise airless rocky exoplanets.

**Extreme Pathways to Interior Composition** At the more extreme end, information about planetary interior compositions can be obtained in a limited set of circumstances where rocky material is directly exposed or destroyed. Polluted white dwarfs are a classic case where the otherwise pristine white dwarf spectrum is polluted by spectral features from rocky materials (e.g., asteroids and boulders; Veras et al. 2024) that have survived the post-main-sequence evolution of their host star and then are imprinted upon the atmosphere of the white dwarf (Xu et al. 2024). JWST has also begun to characterize the infrared spectra of debris around polluted white dwarfs (Reach et al. 2025), providing complementary constraints on the composition of disrupted planetary material. Similarly, disintegrating planets have been proposed as a means to directly study the interior composition of small, hot, rocky exoplanets that are actively evaporating and producing a comet-like dust tail that can be seen transiting the star (Bodman et al. 2018; Okuya et al. 2020). Recent JWST observations have begun to study such objects using transmission spectroscopy (Tusay et al. 2025), and ongoing observational studies are likely to advance this novel approach. While these extreme scenarios occur in environments distinct from the warm rocky planets that are the focus of this review, they provide valuable context for the diversity and bulk composition of exoplanetary materials. These systems thus offer complementary constraints on exogeochemistry, which through synthesis may help to inform interpretations of the more indirect observables discussed throughout this work.

## 4.2 Testing the Prevalence of Basalt: Distinguishing Between Different Surface Compositions

In the case of non-detections of atmospheres on some—or even most—rocky M-dwarf planets, we would be handed the rare opportunity of probing planetary surfaces directly with our observations. We could then ask an equally exciting population-level question: *do rocky planets share a dominant surface composition?* Understanding the variability in the composition of the surfaces of rocky exoplanets would provide us with valuable information about their interior bulk makeup, thermal history, differentiation, and other planetary processes.

Theoretical modelling studies discussed in Sect. 3.2 suggest that mafic rocks, similar to basalt, could be relatively common on hot rocky exoplanets, particularly those without atmospheres. Meanwhile, this review posits that it is unlikely for bona fide granite to cover a large fraction of a bare rock surface, if that planet never had the water[1] needed to form granite in the first place. This prediction is largely founded in: *(i)* petrological modeling of crust compositions based on observed stellar abundance variability (Fig. 4 and Guimond et al. 2024); *(ii)* the observed prevalence of basalt across differentiated rocky bodies in the Solar System (Taylor and McLennan 2008; Plesa et al. 2024); and *(iii)* the fact that the volume of evolved rocks formed from fractional crystallisation is modest at best. That is to say, if somehow a planet were to be covered in granite but were airless, that crust would have had to have formed during an earlier era when liquid water (and, presumably, an atmosphere) had been present. However, we can still envisage certain explanations for why a felsic crust could exist; Sect. 4.2.2 gives these explanations, which are seemingly unlikely but not ruled out.

[1] This “water” is not liquid water taken from oceans; it could be water from e.g., crustal hydrous minerals that decomposed during heating.

Current and anticipated observations are providing the first tests of whether basalt is ubiquitous on rocky bodies around other stars (e.g., Zieba et al. 2026). If photometry indeed suggests similar, relatively low albedoes for many exoplanets (i.e., high dayside brightness temperatures in Fig. 2), this could indicate similar surface characteristics on these planets. Their actual mineralogies could be constrained from photometry *only to the extent that* other factors affecting albedo are accounted for: regolith size, surface temperature, and subsurface temperature gradients can all have a stronger effect on albedo than mineral makeup itself (Fortin et al. 2024; Paragas et al. 2025; Lyu and Koll 2026), while space weathering acts over time to alter the original surface (Sect. 3.3). Spectral or multi-colour observations would be available for fewer targets but could provide better compositional constraints than photometric albedo alone (Hu et al. 2012). Thus, confidently distinguishing a basaltic crust of an exoplanet from a non-basaltic one will hinge on knowing how potential environmental factors link to observed thermal emission, even for a single rock type (Fortin et al. 2022, 2024; First et al. 2025; Tenthoff et al. 2024; Hammond et al. 2025; Paragas et al. 2025; Lyu and Koll 2026).

### 4.2.1 How Well Can We Distinguish Crust Types?

Discriminating basaltic from felsic or ultramafic crusts is intrinsically challenging because emissivity features depend on temperature, grain size, and the mixing of mineral phases. As a result, single-band photometry produces compositional ambiguities and is insufficient for precise determinations. Mid-infrared eclipse spectroscopy will likely be needed.

For airless planets, the direct observable is the dayside emission spectrum, which enables measuring the brightness temperature. Temperature, in turn, reflects the combined effects of incident irradiation, surface albedo/emissivity, and thermal inertia, which become difficult to disentangle. Low-albedo surfaces approach the maximum temperature limit, while higher-albedo surfaces can modestly reduce the dayside temperature and thus observed eclipse depth. In the mid-infrared, silicate minerals produce broad emissivity features, including the transparency feature at 4–8 μm, and the Si–O stretching feature at 7–12 μm (Salisbury and Walter 1989; Hu et al. 2012; First et al. 2025), seen most prominently in the felsic model shown in the left panel of Fig. 1 (from Zieba et al. 2026). Detecting such features would be evidence for silicate crusts.

To what extent can a basaltic or ultramafic crust be distinguished from a granite crust? Initial work by Hu et al. (2012) showed that the eclipse depths associated with these mineralogies vary by $\sim$2 ppm in both the 7–13 μm band and the 15–25 μm band, and that ultramafic crusts further exhibit a distinct signal in the difference between geometric albedos measured in the K (2.2 μm) and J (1.25 μm) bands. First et al. (2025) found that MIRI has the potential to identify hydrous minerals (amphibole, serpentine) in mafic rocks with $\sim$20 ppm precision in eclipse depth (or $\sim$20-30 eclipses). Although these minerals present would signal the existence of past or present water, serpentine-group and clay minerals do not necessarily remain stable at the high surface temperatures of the potential target planets (e.g., Klein et al. 2013). Updating and expanding upon existing libraries of lab-measured rock emissivities would serve to improve such comparisons against observations (e.g., Hu et al. 2012; First et al. 2025; Paragas et al. 2025; Hammond et al. 2025).

Space weathering could be implicated on airless worlds through detecting very dark surfaces (Lyu et al. 2024). Indeed, thus far, JWST-measured rocky surfaces seem to be quite dark (e.g., Fig. 2; see also Zieba et al. 2026). Regolith grain size has a large effect on surface albedo. Large grain sizes may also explain dark surfaces, but this confounding scenario may be addressed through observing the non-Lambertian thermal beaming effect, where surface grain roughness causes thermal radiation to be preferentially re-emitted in the direction of illumination (Lagerros 1998; Rozitis and Green 2011). Given the directional characteristics of thermal beaming, it is best tested using thermal emission phase curves of airless rocky exoplanets, such as LHS 3844 b (Kreidberg et al. 2019, stay tuned for results from JWST Program GO 4008 Zieba et al. 2023a).

However, non-detections or featureless emission spectra are inherently ambiguous. Muted spectral structure may arise from insufficient signal-to-noise, intrinsically weak emissivity contrasts, space-weathered regoliths, or thin atmospheres partially masking the surface. Likewise, a reduced dayside temperature may reflect either atmospheric heat redistribution or a higher-albedo surface. Breaking these degeneracies may ultimately require joint analyses of transmission, emission, and phase curve data.

As usual in exoplanet science, disk-integrated planetary observations pose an additional challenge even for precise emission spectroscopy as mixtures of surface types become blended and more difficult to positively identify. Surface spectral features are sensitive to mineral-scale properties, but surface geological units may be made of many minerals, and the visible face of the planet from where the signal emits may be made of many geological units. These seemingly-standard surface characteristics poses a significant challenge even for Solar System planetary geology, where again, Venus is a useful point of comparison and reference case. Low-resolution IR spectral imaging of Venus is possible from orbit, but faces a limited ability to distinguish different surfaces beyond bulk rock composition due to narrow NIR opacity windows down to the surface (Haus and Arnold 2010) and substantial atmospheric scattering that blurs spatially distinct surface (Helbert et al. 2008). For example, mineralogy derived from 1 μm emissivity measurements suggest that Tessera terrain have a lower emissivity than the presumably basaltic Venus plains, which would be consistent with more silica-rich or felsic materials (Ford and Pettengill 1983; Gilmore et al. 2017). In this way, Venus’ thick atmosphere reduces surface remote sensing sensitivity to a level that is relatable to the nascent capabilities on airless hot rocky exoplanets. The upcoming DAVINCI mission’s Venus Descent Imager (VenDI; Garvin et al. 2022) will aim to distinguish basalt from granite. Distinguishing more subtle differences will be challenging and is less clear at this time (D’Incecco et al. 2025). Nonetheless, it is expected that the upcoming missions DAVINCI, VERITAS (Smrekar et al. 2022), and EnVision (Helbert et al. 2019) will greatly advance our understanding of Venus mineralogy (Gilmore et al. 2023), which may in turn provide a feedback to improve our predictive and interpretive capabilities for exoplanet surface characteristics and processes (Kane et al. 2019; Way et al. 2023).

For now, exoplanet science will benefit from focusing on these higher-level goals, such as being able to distinguish large-scale differences in rock composition, and thus test the hypotheses that basalt is the standard outcome. Do small worlds close to their stars consistently have ultramafic crusts? Or can we find evidence of something else to upend our expectations?

#### 4.2.2 What Does It Mean to Observe a Mafic or Felsic Surface?

Observing mafic surfaces on many rocky exoplanets would confirm the hypothesis that planets tend to form secondary crusts by partial melting. Without a more detailed crust mineralogy combined with petrological modelling or experiments, a “basaltic” crust need not mean an exactly “Earth-like” composition: Mars’ crust is basaltic yet its mantle contains about twice as much iron compared to Earth. Further, it should be noted that “hot rocky planets” constitute a biased sample: any trends here do not necessarily extrapolate to all rocky worlds. For example, tidally-locked rocky planets could exhibit unique, asymmetric tectonic regimes (Leconte 2018; Meier et al. 2021, 2023, 2024), likely affecting the (re-)melting histories of their crusts.

If higher precision, multi-colour or -spectral observations are possible, then finer details could in principle be inferred about the geodynamics and melting processes on a particular planet. For example, higher MgO contents would indicate a higher melt fraction and hotter interior. Conversely, ruling out a largely basaltic or ultramafic surface on an airless planet would require a novel or unusual geological explanation. In the scenario that an observation implies a felsic crust on an exoplanet, we propose a few non-exhaustive, speculative explanations:

1. The bulk planet is much richer in Si compared to Mg than the terrestrial planets, in principle even stabilizing quartz in the mantle (Putirka and Rarick 2019; Guimond et al. 2023, 2024)—although note that there is limited experimentally-constrained thermodynamic data on such compositions. Figure 4 shows that the partial melting process that produces basalt on Earth could indeed produce secondary crusts of rhyolite (an extrusive volcanic rock of felsic composition) for the most Si-rich mantles. Measuring a high Si/Mg in the host star would support this explanation.
2. The surface is dominated by a remnant, primordial felsic flotation crust, analogous to the lunar highlands. There is little current understanding of whether more massive bodies could produce a similar felsic flotation crust, although the idea has been proposed in some petrologic modeling studies (e.g., Kawai et al. 2009; Harrison 2009; Santosh et al. 2017).
3. The planet has undergone large-scale melting of secondary crust, enough to produce huge cumulative volumes of felsic magmas from either low-degree partial melting or extreme fractional crystallisation (as discussed in, e.g., Lee et al. 2025). This process would require a mechanism to either heat the crust (e.g., subsidence) or lower its melting temperature (e.g., an influx of volatiles). These magmas then extruded (to form rhyolite), or were exposed through impact cratering.

## 4.3 Testing Whether Atmospheres Are Sustained for the Hottest, Magma-Ocean-Bearing Planets

Although this review is focused primarily on the physical processes and observables of planets cool enough to not or no longer possess magma oceans, the simplified picture suggested by the cosmic shoreline may be falsified by a class of planet that maintains atmospheres at extremely high temperatures. Measurements of several highly irradiated exoplanets ($T_{eq} > 2000$ K) are found to be statistically inconsistent with a bare-rock surface (Zieba et al. 2022; Hu et al. 2024; Teske et al. 2025; Coy et al. 2026), instead suggesting that thin mineral vapor atmospheres ($\sim$0.1–0.01 bar) may be cooling the daysides of these planets (see Fig. 2 and Zhang et al. 2024). While much of the conceptual focus of testing the cosmic shoreline has been to identify how cool a planet must be for atmospheres to survive, these recent results offer a separate path for atmospheres wherein planetary-scale magma oceans enable the presence of substantial atmosphere for ultra-hot planets in a regime of vigorous outgassing. These cases are sufficiently hot so as to be observationally well-suited for follow-up observations using thermal emission spectroscopy or full phase curve measurements, with some observational efforts already underway (via JWST Cycle 3 General

Observer Program #4818; Weiner Mansfield et al. 2024a). We expect fruitful advances in the near term in our understanding of these ultra-hot rocky worlds, including their atmospheric and interior compositions, and how they may upend the simple notion of the cosmic shoreline and enrich our perspective on which rocky planets possess atmospheres and which processes dominate in different irradiation regimes. For more detailed information on magma ocean-atmosphere interactions and observables, please refer to the recent reviews by Suer et al. (2023), Lichtenberg and Miguel (2025), Steinmeyer et al. (2026).

## 5 Conclusion

In the JWST era, the most informative observations of rocky exoplanets focus on a select population of warm to hot planets, specifically in M-dwarf systems, where measurements of atmospheres and exposed surfaces can test atmospheric loss, interior evolution, and crustal diversity. The emerging JWST view of hot rocky exoplanets is intriguing. At the most basic level, the first question is whether these planets possess substantial atmospheres or instead have surfaces exposed directly to space. Either outcome carries important geophysical information. A thick atmosphere would imply that volatile delivery, interior degassing, and atmospheric retention have overcome the intense irradiation environments of close-in rocky planets. An airless or thin-atmosphere planet offers the rare opportunity to study the surface of an extrasolar rocky world directly through its thermal emission.

In Sect. 3, we discussed how the surface composition of hot rocky worlds cannot be inferred uniquely from their bulk density, irradiation level, or equilibrium temperature alone. Crustal composition reflects a coupled history of mantle composition, extent and efficiency of melting, tectonic regime, and subsequent exogenous surface modification. Nevertheless, broad expectations can be drawn. If most rocky exoplanets possess silicate mantles broadly analogous to those of Earth and Mars, secondary crusts formed by partial melting should often be mafic, broadly basaltic to basaltic-andesitic, with diversity introduced by host-star chemistry, interior thermal state, and melt fraction. More evolved felsic crusts, primordial flotation crusts, evaporite-rich surfaces, stripped cores, or strongly space-weathered regoliths remain possible, but would point to more specific or unusual geological histories.

In Sect. 4, we confronted what portion of the atmospheric and geological diversity is observable in the near term. Transmission spectroscopy, secondary eclipses, and phase curves each probe different aspects of hot rocky planets, but also carry distinct limitations. Transmission spectra can reveal extended, spectrally active atmospheres. Yet flat spectra may also result from atmospheres composed of heavy species, clouds, or bare rock surfaces, while stellar contamination may introduce false features. Secondary eclipses and phase curves are especially powerful for testing whether atmospheres efficiently redistribute heat, but eclipse depths alone can be degenerate with surface albedo and emissivity. We emphasize that, “airless” is an observational statement, usually meaning that no atmosphere thick enough to produce detectable absorption or efficient heat redistribution has been identified.

These considerations make hot rocky exoplanets a natural population for testing the cosmic shoreline in M-dwarf systems and for determining whether exposed rocky surfaces share common geologic outcomes. If many hot rocky planets prove to be airless, then their thermal emission will become a new tool for comparative planetology, enabling tests of whether basaltic surfaces are common, whether surface darkening by space weathering is widespread, and whether high-albedo or felsic surfaces exist on these hot worlds. At the hottest end, magma-ocean planets may complicate the simplest atmospheric-loss picture by sustaining putative mineral vapor atmospheres even in irradiation regimes where an Earth-like atmosphere would erode.

Several gaps remain in our ability to understand hot rocky exoplanets, and these gaps define useful directions for future work. First, expanding the catalog of visible and near-infrared reflectance measurements and mid-infrared emissivity spectra for plausible planetary surface materials will enable more robust interpretations of airless exoplanets. This can be accomplished through additional laboratory measurements of both common and exotic materials, as well as field measurements from analog sites on Earth and remote observations throughout the Solar System. Second, given the early stage of rocky exoplanet characterization, additional JWST observations of hot rocky planets will be critical. These include observations of more targets to build up a larger sample of characterized planets, dayside eclipse photometry in additional MIRI bandpasses for already observed targets (e.g., F1280W, F1800W, etc.), and paired emission photometry and transmission spectroscopy to test whether different observing methods yield consistent high-level interpretations.

Beyond JWST, future missions and mission concepts (see Lagage et al. 2026, in this collection) will extend these studies to different characteristics and populations of rocky planets, including cooler and more temperate worlds, and planets around earlier-type stars. Future direct imaging at optical wavelengths with NASA’s Habitable Worlds Observatory (HWO) will enable studies of surface albedo and potentially scattering phase functions for lower-temperature planets. Future mid-infrared observations with mission concepts such as the Large Interferometer for Exoplanets (LIFE; Quanz et al. 2022) would be well suited to provide transformational advances in the study of hot rocky exoplanets beyond JWST. In this way, current work with JWST is laying the foundation to connect the atmospheres, surfaces, and interiors of terrestrial worlds beyond the Solar System.

**Funding Information** Open access funding provided by Swiss Federal Institute of Technology Zurich. J.L.Y. acknowledges funding support from NASA through the Exoplanets Research Program (XRP) Grant No. 80NSSC23K0264. D.L.L. was supported by the Swiss National Science Foundation (grant number 219815). C.M.G. was supported by the ETH Postdoctoral Fellowship. F.M. acknowledges support from the Carnegie Institution for Science and the Alfred P. Sloan Foundation under grant G202114194.

## Declarations

**Competing Interests** The authors declare no competing interests.

## Authors and Affiliations

**Jacob Lustig-Yaeger[1] · Claire Marie Guimond[2] · Hannah Diamond-Lowe[3] · Avi M. Mandell[4] · Paul K. Byrne[5] · Diogo L. Lourenço[2] · Svetlana Berdyugina[6,7] · Tilman Spohn[8] · Renyu Hu[9,10] · Francesca Miozzi[11,12] · Elsa Ducrot[13,14] · Tim Lichtenberg[15] · Brice-Olivier Demory[16]**

✉ Jacob Lustig-Yaeger
Jacob.Lustig-Yaeger@jhuapl.edu

✉ Claire Marie Guimond
claire.guimond@physics.ox.ac.uk

Diogo L. Lourenço
diogo.lourenco@eaps.ethz.ch

[1] JHU Applied Physics Laboratory, 11100, Laurel, 20723, MD, USA

[2] Institute of Geophysics, Department of Earth and Planetary Sciences, ETH Zurich, Sonneggstrasse 5, Zurich, CH-8092, Switzerland

[3] Space Telescope Science Institute, 3700 San Martin Drive, Baltimore, MD, 21218, USA

[4] NASA Goddard Institute for Space Studies, New York, USA

[5] Department of Earth, Environmental, and Planetary Sciences, Washington University in St. Louis, 1 Brookings Drive, St. Louis, 63130, MO, USA

[6] Istituto ricerche solari Aldo e Cele Daccó (IRSOL), Faculty of Informatics, Universitá della Svizzera italiana (USI), Via Patocchi 57, Locarno, 6605, Switzerland

[7] Euler Institute, Faculty of Informatics, Universitá della Svizzera italiana (USI), Via Buffi 13, Lugano, 6900, Switzerland

[8] Institute of Space Research, DLR, Rutherfordstrasse 2, Berlin, 12489, Germany

[9] Jet Propulsion Laboratory, California Institute of Technology, Pasadena, 91109, CA, USA

[10] Department of Astronomy & Astrophysics, The Pennsylvania State University, University Park, PA 16802, USA

[11] Earth and Planets Laboratory, Carnegie Institution for Science, 5241 Broad Branch Rd NW, Washington, DC 20015, USA

[12] Present address: Department of Earth and Planetary Sciences, ETH Zürich, Zürich, Switzerland and Department of Earth and Environmental Sciences, University of Pavia, Pavia, Italy

[13] Université Paris-Saclay, Université Paris Cité, CEA, CNRS, AIM, 91191, Gif-sur-Yvette, France

[14] LIRA, Observatoire de Paris, Université PSL, CNRS, Sorbonne Université, Univ. Paris Diderot, Sorbonne Paris Cité, 5 place Jules Janssen, 92195 Meudon, France

[15] Kapteyn Astronomical Institute, University of Groningen, P.O. Box 800, 9700 AV Groningen, The Netherlands

[16] Center for Space and Habitability, University of Bern, 3012, Bern, Switzerland